# Modelling Templates: an open, object-oriented modelling language for engineers and agents

*Mehdi Tarkian*

*Department of Management and Engineering, Division of Product Realisation, Linköping University, SE-581 83 Linköping, Sweden · mehdi.tarkian@liu.se · ORCID 0009-0003-6305-8621*

*Abstract*

Product development rests on model descriptions owned by proprietary files and reachable only through vendor interfaces. Knowledge-based engineering, design optimisation and product lifecycle management have built considerable automation on these descriptions, but every integration remains an adapter to a model it cannot fully read. Agent harnesses, in which language models carry out engineering tasks through tools, are likely to become the next integration layer, and on closed models they only add adapters. This paper argues that the model description must change and introduces Modelling Templates (.mt), an open, object-oriented modelling language for engineering models with declarative classes, inheritance and replaceable components, typed ports with units, class libraries and synchronised views of one textual source. User-defined classes receive the same guarantees as library classes, connections are explicit and typed, the structure of a model can be analysed without execution, and changes are structured operations verified before review. In LOOM (Lab for Object-Oriented Modeling), the environment implementing .mt, a declared class becomes part of a knowledge graph and available to agents through the harness's contract tools, without curation or automation scripts. Instead of following a procedure written for one task, an agent plans a route through this graph for each request, and LOOM verifies every proposal before an engineer reviews it. The language is applied first to exact geometry and demonstrated in four cases from aerospace, automotive production, robotics and architecture, whose case models were written with general-purpose coding agents. Controlled comparisons and multidisciplinary use are left to subsequent papers.

## 1 Introduction

The power loom transformed textile production by automating how individual threads are combined into fabric. Product development has seen automation of many individual tasks, from parametric modelling to simulation and optimisation, yet the threads between these tasks are still tied largely by hand. This paper argues that the reason lies less in the tasks than in how engineering models are described and proposes a different description.

### 1.1 Closed model descriptions and their consequences

Since the introduction of feature-based parametric CAD, the description of a product model has been owned by the tool that creates it. Geometry, parameters, features and the history that connects them are stored in proprietary formats and can be reached only through the application and its programming interface. Neutral exchange standards such as STEP make geometry portable (ISO, 2025), and AP242 now also covers parametric and constrained geometry, but exchanges that carry only explicit geometry lose the parametric history and design intent of the model, which can then be passed on but not continued (Safdar et al., 2020). As Verhagen et al. (2012) observe, exchange standards transfer one state of a design, not the knowledge embodied to generate it. The economic effect has been estimated: imperfect interoperability was found to cost the US automotive supply chain at least one billion dollars per year (Brunnermeier & Martin, 1999) and the US capital facilities industry 15.8 billion dollars in 2002 (Gallaher et al., 2004). These costs are not caused by any single decision. They follow from an arrangement in which every model description is private to its tool, so that every connection between tools must be built and maintained as a separate adapter.

## 1.2 Automation and knowledge-based engineering

Considerable automation has nevertheless been built on top of this arrangement. Template-based approaches made reusable geometry the building block of design automation and multidisciplinary optimisation of aircraft and industrial robots (Amadori et al., 2012; Tarkian, 2012; Tarkian et al., 2012). Rule and knowledge modules embedded in CAD systems attach checks and reactions to features and parameters. Optimisation frameworks couple analyses into automated workflows (Gray et al., 2019), and product lifecycle management and the digital thread aim to connect models across the life cycle (Singh & Willcox, 2018). All of these work through the programming interfaces of the tools they connect. When a model fails or a configuration changes, they respond where the problem appears, with a further rule, script or adapter. They address the consequences of tool-bound model descriptions, not the descriptions themselves.

Knowledge-based engineering (KBE) languages such as ICAD, GDL and ParaPy describe a product as a hierarchy of objects defined by classes, with rules attached to the classes rather than to an individual model, and generate geometry and analysis models from that declaration (La Rocca, 2012; Cooper & La Rocca, 2007). KBE thus addressed the model description itself, but largely on proprietary platforms, for specialist developers and without a shared language standard. It also has the longest record of trying to capture engineering knowledge in digital tools and reuse it, and two systematic reviews a decade apart document how difficult this has proved. Verhagen et al. (2012) reviewed 50 contributions published from 1998 to 2010 and found that applications were developed case by case, that captured knowledge was held as context-less data and formulas with no route back to its meaning, and that knowledge was rarely reused across applications and platforms. Kügler et al. (2023) reviewed 160 contributions from 2012 to 2021 and concluded that these challenges remain unsolved. 90 % of the implementation case studies reported no development methodology, 86 % reported no quantitative assessment, none documented how its knowledge base was developed, and none of the ontologies in the reviewed sample was reused beyond the application it was built for.

Both reviews concern KBE, but the challenges they document are not specific to it. They arise wherever engineering knowledge must be captured in, and reused across, the digital tools of product development. Knowledge is expressed in one tool's representation, connected to models that the tool cannot fully read, and documented, if at all, in a second artefact that drifts from the first. These are consequences of the arrangement described in Section 1.1 rather than of any particular automation technique, and they are used in this paper as evidence about that arrangement. Improvements are possible within it, but the arrangement itself works against integration, reuse and automation. The response proposed here is therefore not a further automation method but a different and open model description.

## 1.3 Agent harnesses as the next integration layer

Language models that use tools (Yao et al., 2023) are now applied to engineering design. Agent harnesses, which combine a language model with tools, permissions, memory and verification, are likely to become a common way of carrying out product development tasks. What such a harness can achieve depends on the interface to the model it acts on. In software engineering, the design of this agent-computer interface has a large effect on agent performance (Yang et al., 2024). In product development, the model description is that interface. Current CAD agents act through the application programming interface (API) of a CAD system, through its scripting interface or through Model Context Protocol servers, as demonstrated on the open-source FreeCAD (Anthropic, 2024; Mallis et al., 2025; Gong et al., 2026). On a closed CAD system, such integration adds one more adapter to a model that the agent cannot fully read, which repeats the pattern of Section 1.2.

## 1.4 Rethinking the model description

Responses to these limitations fall into two groups. First is to integrate the existing landscape through standards, middleware and interfaces. Second approach is new architectures in which the model description itself is designed differently. This paper belongs to the second group. It introduces .mt, an open modelling language that applies the design principles of Modelica (Modelica Association, 2026; Fritzson, 2014) to engineering models that are constructed rather than simulated, beginning with exact geometry. .mt is designed to be readable by engineers and by machines. The same declared structure that engineers read in source, node and 3D views is the structure from which LOOM derives a knowledge graph and the typed tools of an agent harness.

The central idea is a change in where design and automation knowledge lives. Instead of being encoded in procedures that each automate one task, it is declared in .mt classes, from which LOOM derives a knowledge graph. An agent plans the route for each request on that graph, and LOOM verifies the result before it reaches the model. Declaring a new class therefore extends both the reusable knowledge of an organisation and the range of tasks that can be automated, without an automation script being written (Figure 1). What distinguishes this from earlier declarative engineering languages and from agents that act on CAD interfaces is that the same declarations that build and configure a model also govern which edits an agent may propose and how they are checked. Here and throughout, a verified change is one that LOOM has checked against the contracts of the classes it uses, compiled and evaluated in the geometry kernel, and summarised as added, changed or removed results before an engineer reviews it. This is not formal verification, and it does not establish design intent, manufacturability or structural adequacy (Section 4.4). This paper introduces the language. It is rolled out first for exact geometry, because much of the knowledge and intent on which downstream processes such as analysis, manufacturing, assembly and inspection depend is stored in the geometry of the product. The multidisciplinary capacity of .mt, in which the same declared models carry analysis, production and life-cycle information, is the subject of subsequent papers.

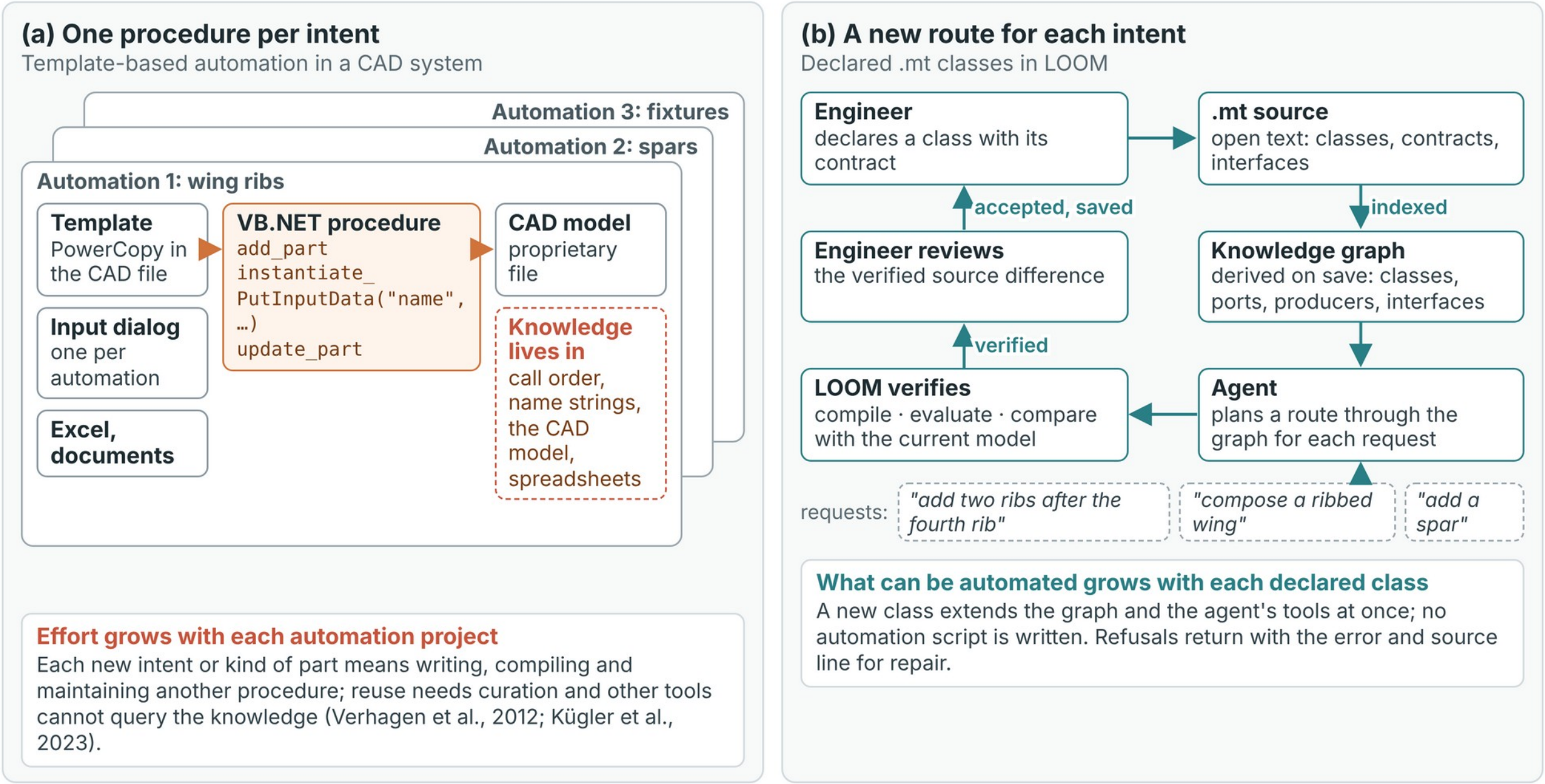

Figure 1. Two ways of automating repetitive design tasks. (a) Template-based automation needs one procedure per intent, and its knowledge sits in call order, name strings, the CAD model and spreadsheets. (b) In LOOM, knowledge is declared in .mt classes, an agent plans a route through the derived knowledge graph for each request, and LOOM verifies every proposal.

The hypothesis behind this work is that an open, declared model description lets agents automate new design tasks without task-specific procedures, so that every declared class extends what agents can do. This paper tests three conditions on which the hypothesis depends: that design knowledge can be declared in .mt, that agents can write and act on it, and that their changes can be verified before review. Three research questions are raised accordingly. RQ1: In its first application, can .mt express reusable, configurable and extensible exact geometry across different domains, and how does the information it declares compare with that of established representations? RQ2: Can general-purpose coding agents author reusable .mt class libraries, which information can be derived from these classes without executing them, and what does a pilot indicate about agents that act through tools derived from their contracts? RQ3: Which errors does verification catch before review, at which stage, and can they be traced to their source? The contributions are (C1) the .mt language and its implementation, (C2) a knowledge graph and zero-curation reuse derived from the declared structure, and (C3) an agent harness in which .mt contracts are the tool interface and every change is verified before review. The language is not specific to geometry, but its evaluation here is: geometry is the first application, and integration across disciplines and the life cycle is addressed in subsequent papers, as is a controlled comparison of effort, comprehension and agent performance with other representations.

# 2 Related work

## 2.1 Requirements

Section 1 leads to seven requirements for a model description that supports integration by design. They are stated before the review so that Sections 2.2 and 2.3 can assess existing approaches against them. Table 1 relates them to the challenges documented by Verhagen et al. (2012) and Kügler et al. (2023). Although both reviews concern KBE, the challenges they document arise wherever engineering knowledge is held in digital tools, and they are used here in that general sense. Each requirement is then justified, together with what partial fulfilment means in Table 2.

*R1 Open description.* The description is openly specified and can be read and evaluated without a vendor runtime. Section 1.1 traced the cost of integration to model descriptions that are private to their tools, and Sections 1.2 and 1.3 showed that automation and agents built on such descriptions remain adapters. A description that only its own application can read cannot be integrated natively by anyone else, including an agent. Approaches that are published but whose main implementation or geometry engine is proprietary meet R1 in part.

*R2 Exact geometry. The description constructs exact boundary-representation geometry. The workflows targeted here, such as machining, finite-element meshing of solids and the exchange of exact boundary representations, build on exact solids. Tessellated geometry, which STEP AP242 can also carry (ISO, 2025) and some flow meshers accept (OpenCFD Ltd, n.d.), suffices for other analyses but loses the exact surfaces. A description that leaves geometry to an external CAD system recreates the boundary that it was meant to remove. R2 is the requirement of the first application, and later applications add requirements of the same kind for their own results.*

*R3 Declarative, object-oriented classes with typed ports and units.* Classes with inheritance and replaceable components let a product family be expressed as a base class and its specialisations, so that a variant states only what differs, as Modelica and KBE languages show. Declarative construction makes the model a statement of what is built from what, rather than a procedure whose intent must be reconstructed by the reader. Typed ports with units make every connection checkable before evaluation. The loss of the Mars Climate Orbiter, after one software component delivered data in English units where the interface specification required metric units (NASA, 1999), illustrates the cost of unit requirements that are specified but not enforced at interfaces. Approaches that offer some of these properties, such as typed parameters without classes or classes without units, meet R3 in part.

*R4 Declared structure.* The classes, contracts, possible components and connections of a model, as well as the conditions it must satisfy, can be identified from the source without executing it. This includes alternative components declared in conditional branches and the declarations from which instances are generated in loops. Such a structure is a prerequisite for indexing, querying, comparing and verifying models at scale, maintaining a knowledge graph consistent with the source, and allowing agents to determine what a model may contain before modifying it. Verhagen et al. (2012) called for a round-trip from application code back to the knowledge it embodies. A decade later, Kügler et al. (2023) still identified insufficient links between knowledge sources and automation. R4 does not imply that model validity can be established without evaluation. The number of instances generated by a loop depends on its inputs, and whether a particular configuration produces valid geometry can only be determined through evaluation by the geometry kernel. R4 requires that evaluation be restricted to declared operations, allowing it to be performed automatically and safely, and that failures be traceable to their corresponding declarations. Approaches in which parts of the model structure, such as stack operands, script components, computed classes or topological references, are resolved only at runtime satisfy R4 only partially.

| Documented challenge | Consequence in digital product development | Requirement | Response in .mt and LOOM | Evidence (Section 6) |
| --- | --- | --- | --- | --- |
| Knowledge held as context-less data and formulas, with no round-trip from code to its meaning (Verhagen et al., 2012); no case study documents the development of its knowledge base (Kügler et al., 2023) | Knowledge cannot be inspected or validated without its author | R4, R5 | Contract, natural-language block and checks in the same source; source, node, configuration and 3D views of one text | Declared facts per class (Table 6); knowledge-graph mapping (Table 3) |
| Geometry-only exchanges transfer an instance of a design, not the knowledge that generated it (Verhagen et al., 2012) | Models can be passed on but not continued | R1, R2 | Open textual description that constructs exact boundary-representation geometry | Cases in four domains (Section 5) |
| Knowledge models kept apart from code and maintained by curation; no ontology in the reviewed sample reused beyond its application (Verhagen et al., 2012; Kügler et al., 2023) | Reuse depends on extra effort that is rarely sustained | R3, R6 | Classes with inheritance and replaceable components; knowledge graph derived from the source on save | New classes reused without changes to the models (RQ1) |
| Case-by-case development; a gap between formal knowledge models and code (Verhagen et al., 2012); 90 % of case studies report no development methodology (Kügler et al., 2023) | Each automation remains a one-off | R3 | Declarative classes are the executable model, so no translation from model to code is needed | Configurations of shared classes without task-specific procedures (Section 5) |
| Manual knowledge acquisition does not scale (Kügler et al., 2023) | Capturing knowledge remains a bottleneck | R7 (in part) | Agents draft classes and changes through contract-derived tools, verified before review | Case libraries written by coding agents (Section 6.3); agent pilot (Table 9) |
| Benefits rarely quantified: 25 of 37 case studies did not report time or cost advantages (Verhagen et al., 2012), and 67 of 78 did not report a quantitative assessment (Kügler et al., 2023) | Claims cannot be compared or transferred | Evaluation design | Predefined tasks and measures; released code and models | Section 6; data availability |

Table 1. Challenges documented by two systematic reviews, read as challenges of digital product development, and the requirements, responses and tests derived from them.

*R5 Synchronised views of one source.* The same model can be read and edited as text, as a graph of connected components and as 3D geometry, and every edit is written back to a single source. Engineers reason about geometry, programmers about text and many designers about node graphs, and separate representations for each would diverge. Modelica shows the benefit of synchronised views (Section 2.3.2), and a single textual source keeps every change reviewable as a difference under version control. Approaches that show several views but edit only one of them, or that have no textual source, meet R5 in part.

*R6 Reuse without curation.* Every class becomes discoverable by type, interface and concept, readable through its contract and instantiable with checked inputs as soon as it is saved, without separately written metadata. Both reviews found knowledge rarely reused beyond the application it was captured for (Verhagen et al., 2012; Kügler et al., 2023), and methodologies that ask engineers to document knowledge in separate models (Sanya & Shehab, 2014; Stokes, 2001) create a second artefact that must be kept consistent with the first. Reuse that depends on extra effort is rarely sustained, so it must be a by-product of modelling. Kügler et al. (2023) caution, however, that richer semantic models are not necessarily reused more, so R6 is treated as a hypothesis to be tested rather than as a property that follows from the design. Approaches whose declared structure allows classes to be discovered automatically, but whose contracts are incomplete or whose libraries require curation, meet R6 in part.

*R7 Agent-native interface.* Agents act through tools derived from the model's own classes and contracts, the model can be evaluated without executing code of unknown effect, and every proposed change is verified before a person reviews it. Yang et al. (2024) showed that the performance of software engineering agents depends strongly on the interface designed for them, and agents that act on CAD through application programming interfaces see operations but not intent (Section 1.3). Because language models are fallible, verification against the model's contracts, and not only against its geometry, is needed before a change is accepted. Approaches whose models are text or reachable through a programmatic interface can be operated by agents and meet R7 in part.

## 2.2 Integrating the existing landscape

Most efforts to overcome the limitations described in Section 1 automate and integrate the existing landscape rather than replace it. Five groups can be distinguished. They are reviewed briefly, because they share a limitation that does not depend on how well each of them is implemented.

*Neutral exchange standards.* STEP (ISO 10303) and its application protocol AP242 exchange boundary-representation geometry, product structure and product and manufacturing information between CAD systems, and are used for long-term archiving in aerospace (ISO, 2025). IFC plays the same role for buildings (ISO, 2024), and AutomationML links plant topology, geometry and control logic in production engineering (AutomationML e.V., n.d.). Their contribution is a vendor-neutral, standardised and durable record of a design. What they exchange, however, is predominantly the result of modelling rather than the model that produced it. Pratt et al. (2005) described the extension of STEP towards parametric, history-based models and demonstrated experimental exchanges, and AP242 now covers parametric and constrained geometry (ISO, 2025). Where an exchange carries only explicit geometry, however, a received model can be inspected, meshed and manufactured but not continued with its design intent intact. Each standard also fixes its vocabulary in a schema, and every mapping between a tool's internal model and the schema is written, and must be maintained, by the tool vendor.

*Knowledge-based engineering inside commercial CAD.* CATIA Knowledgeware with its Engineering Knowledge Language and Siemens NX Knowledge Fusion embed rules, checks and generative scripts in the CAD system (Dassault Systèmes, n.d.; Siemens Digital Industries Software, n.d.). Amadori et al. (2012), Tarkian (2012) and Tarkian et al. (2012) showed that high-level CAD templates, parametric models instantiated and configured through the CAD application programming interface, can generate aircraft and industrial robot geometry robust enough for automated multidisciplinary optimisation. These approaches exploit mature geometry kernels and the familiarity of engineers with their CAD system, and they are in industrial use. Their knowledge, however, is stored in the vendor's format and can be executed, and in most cases read, only inside that system. A template's interface consists of parameter names and published geometry rather than a declared contract, so its correct use depends on documentation and on the experience of its author, and automation scripts must be revised when the interface changes. Verhagen et al. (2012) identified the resulting black-box character and low reuse as central problems of knowledge-based engineering in practice, and Kügler et al. (2023) found them unresolved a decade later.

*Design optimisation frameworks.* OpenMDAO, described by Gray et al. (2019), and commercial process-integration environments represent analyses as components with declared inputs and outputs, couple them through solvers and compute derivatives for gradient-based optimisation. They made the interfaces between analyses explicit and enabled the optimisation of large coupled systems. Geometry enters such a framework as one more component, a wrapper around a CAD system or geometry tool whose design variables are the parameters the wrapper exposes. The framework knows the variables but not what the model means, so a change of topology or a new concept requires a new or modified wrapper, and the knowledge of how the geometry is constructed remains inside the wrapped tool.

*Lifecycle management and the digital thread.* Product lifecycle management systems manage files, versions, product structures and change processes, and the digital thread, as formulated by Singh and Willcox (2018), links data and models across the life cycle so that decisions can be traced and later phases can inform design. They provide configuration control and traceability that no single tool offers. The managed objects are, however, documents: a native CAD file is stored and versioned as a whole, and its content is accessible only through the native application or derived formats. Links therefore connect files and metadata rather than the parameters, features and constraints inside them, and traceability ends where the file begins.

*Agents on CAD interfaces.* Most recently, language-model agents have been connected to CAD systems. Mallis et al. (2025) give a vision-language model the FreeCAD Python interface as a tool for solving general CAD tasks, and Gong et al. (2026) wrap FreeCAD modelling primitives as Model Context Protocol tools (Anthropic, 2024) and train agents to use them with curriculum-based online reinforcement learning. These systems open CAD to natural-language requests without requiring a new model format. What the agent sees, however, is an application programming interface and the geometry it produces: design intent, admissible ranges and the reasons behind a construction are not available to it, verification is limited to geometric checks, and each CAD system needs its own server.

These efforts have delivered real benefits, and many products are developed with them today. They share one limitation that better implementation cannot remove: each adds an adapter to a model description that it cannot fully read or safely change. The semantics of the model are reconstructed at every boundary, the number of adapters grows with the number of tools, and every new release of a tool can invalidate them. Improvements within this arrangement are possible, but they work against the arrangement rather than with it.

## 2.3 New architectures

Since the 1980s, a second line of work has redesigned the model description itself rather than connecting existing ones. It is reviewed here in more depth, in seven groups. For each group, the review describes how it works, what it contributes and where it falls short, and assesses it against the requirements of Section 2.1. These are an open description that can be read without a vendor runtime (R1), exact geometry (R2), declarative, object-oriented classes with typed ports and units (R3), a declared structure that can be analysed without execution (R4), synchronised views of one source (R5), reuse without curation (R6) and an agent-native interface (R7). Table 2 in Section 2.4 summarises the assessment.

### 2.3.1 Knowledge-based engineering languages

KBE languages describe a product as a tree of objects defined by classes. In ICAD and the Lisp-based GDL and AML, in Intent!, which became part of NX Knowledge Fusion (La Rocca, 2012), and in the Python-based ParaPy, a class declares input slots, computed attributes and child objects. Attributes are evaluated on demand and cached, and dependency tracking invalidates dependent values when an input changes (Cooper & La Rocca, 2007; ParaPy B.V., n.d.; TechnoSoft Inc., n.d.). Classes inherit from other classes, child objects can be generated in sequences, and geometry is produced by calling a kernel from computed attributes. La Rocca (2012) identifies this combination of object orientation, declarative style and demand-driven evaluation as the core of the technology. On this basis, La Rocca and van Tooren (2008) defined High Level Primitives, classes for the recurring aircraft components, namely wing trunks, fuselage sections, engines and connection elements, and Capability Modules that derive aerodynamic, structural and mass models from the same instances. The resulting Multi-Model Generator generated geometry and discipline-specific analysis models for both conventional and novel aircraft configurations (La Rocca, 2011).

KBE languages were the first to make the product model an object-oriented program owned by the engineer, with inheritance, product families and automatic generation of models for many disciplines. They remain the most mature approach for deriving discipline models from one product model, and High Level Primitives showed that a small vocabulary of well-designed classes can span a large design space.

Their shortcomings for the present purpose follow from being embedded in a general-purpose host language. Inputs are declared by name but not by type, unit or domain unless validators are written for them. Computed attributes are arbitrary Lisp or Python expressions whose result type is not declared, objects refer to each other through paths resolved at run time, and the type and number of child objects can themselves be computed. Which objects a model contains and how they depend on each other is therefore known only after evaluation. Development environments show the object tree and the geometry, but there is no textual source that these views edit. Most implementations are commercial, although GDL also has an open-source edition, Gendl, released under the AGPL (Genworks International, n.d.). Verhagen et al. (2012) found that KBE applications are rarely reused beyond their original purpose, and methodologies such as MOKA, edited by Stokes (2001), responded by asking engineers to document knowledge in separate models that must then be kept consistent with the code. In terms of Table 2, KBE languages construct exact geometry (R2) and are only partly open, typed and supported by views (R1, R3, R5). Their structure cannot be read without execution (R4), and their reuse depends on documentation (R6). Agents can write their code, and Gendl offers a general Model Context Protocol interface (Genworks International, n.d.), but tools are not derived from declared contracts and changes are not verified before review (R7).

### 2.3.2 Declarative object-oriented modelling languages

The shortcomings identified in Section 2.3.1 do not stem from object orientation itself. KBE has been defined as a merging of object-oriented programming, artificial intelligence and CAD (Chapman & Pinfold, 1999), and its languages are object-oriented (La Rocca, 2012). They stem from where the object orientation resides. In existing KBE languages, classes are written in a general-purpose host language and the model is the result of executing them: which objects exist, how they refer to each other and even which class an object has can be computed at run time, which is why their structure is known only after evaluation. Declarative object-oriented modelling languages, from UML and SysML to Modelica, place object orientation in the model description itself. Classes are declared rather than programmed, and in the most complete of these languages so is the instance structure: components are declared with their types, interfaces are typed connectors with units, connections are explicit statements, and variation points are declared and checked statically. Both approaches use classes, inheritance and libraries, but only a description whose instance structure is also declared can be read, checked and exchanged without being executed. Modelica is the most mature example.

Modelica, maintained as an open specification by the Modelica Association, describes dynamic physical systems with declarative classes, as presented by Fritzson (2014) and in the language specification (Modelica Association, 2026). A model consists of components and equations. Connectors declare typed variables with units, and connect statements generate the equations that couple components without fixing a direction of computation. Classes inherit with extends, components declared replaceable can be redeclared within a constraining class, packages form libraries such as the Modelica Standard Library, and annotations store icon, diagram and documentation information so that tools present the same source as text and as a diagram. A Modelica tool flattens the class hierarchy into differential-algebraic equations and simulates them. Because this structure is declared, Eckstädt et al. (2023) could transcribe Modelica models into knowledge graphs with an ontology without simulating them. SysML v2, adopted by the Object Management Group in 2025 (Object Management Group, 2025), rebuilds systems modelling on a formal kernel with definitions and usages, ports, connections, constraints and requirements, units from a quantity library, equivalent textual and graphical notations, and a standard application programming interface for querying and changing models.

Modelica is the clearest demonstration that an open, declarative, object-oriented description can carry modelling practice across many tools and organisations, and .mt adopts its principles deliberately (Section 3.1). SysML v2 adds a standard interface through which machines can query and modify models. Neither language constructs geometry. In Modelica, geometry appears as visualisation of multibody components and as externally created shape files. A Modelica library for solid modelling would have to call a geometry kernel through external functions, which are opaque to the language and undo the structural readability it otherwise provides, and acausal connections do not match construction, in which each operation consumes defined inputs. SysML v2 describes architecture, behaviour and requirements, and its model libraries define spatial items and basic shapes (Object Management Group, 2025). In terms of Table 2, both languages meet R1, R3, R4 and R5 but not R2. Their declared structure allows knowledge graphs to be derived, but reuse still depends on curated libraries (R6 in part). Agents can read and write their text and, for SysML v2, use its standard interface, but neither derives tools from contracts or verifies changes (R7 in part).

### 2.3.3 Design languages

Graph-based design languages, described by Vogel and Rudolph (2018), separate engineering knowledge into vocabulary and rules. The vocabulary is a set of UML classes for the concepts of a domain, with attributes and associations. The rules are graph transformations, also expressed in UML, that create, connect and modify instances of these classes. A design compiler executes a production system, an ordered sequence of rules, to build a central design graph, and model generators translate this graph into CAD geometry, simulation models and other discipline representations. The approach has been applied to aircraft, satellites and other complex systems, and its main implementation is a commercial design compiler (Vogel & Rudolph, 2018).

Design languages aim explicitly at reusable and re-executable design knowledge, and they are the closest academic counterpart to the present work: the vocabulary is an object-oriented concept model, the design graph is a typed instance graph comparable to a knowledge graph, and one source generates several discipline models. Object orientation is not what separates them from Modelica or .mt: the vocabulary consists of UML classes, and Vogel and Arnold (2020) extended it with class methods and interfaces. The difference lies in what is declared. The vocabulary, the rules and the sequence in which they are applied are all modelled (Vogel & Rudolph, 2018), but the design itself, the instance graph, is the result of executing that sequence, and its content depends on the order in which the rules are applied. Geometry is not described in the language either but produced by model generators that map graph elements to a CAD system, so the exact geometry depends on generator code outside the vocabulary. The cited publications do not treat units and value domains as part of the formalism, and the diagrams are edited in a UML tool rather than synchronised with a textual source and a 3D view. Sanya and Shehab (2014) pursue a related goal with an ontology framework that captures KBE knowledge for platform-independent reuse, at the cost of an ontology maintained separately from the executable code. In terms of Table 2, design languages produce geometry only through CAD (R2) and meet the other requirements in part: the method is published but the main implementation is commercial (R1), classes are object-oriented and typed but units are not part of the formalism (R3), the vocabulary and rules are readable but the design graph requires execution (R4), and views, reuse and machine access are available but not integrated (R5 to R7).

### 2.3.4 Open geometry for design optimisation

The Engineering Sketch Pad (ESP) of Haimes and Dannenhoffer (2013) is an open-source, feature-based solid modeller built on Open CASCADE. A model is a script of statements, executed on a stack of bodies, that create primitives, sketches and lofted bodies and combine them with Boolean operations. In current versions, design and configuration parameters are declared with bounds, assertions check conditions, user-defined components encapsulate reusable sequences behind an interface of named inputs and outputs, attributes attach information for analysis tools, and sensitivities of the geometry with respect to design parameters are computed analytically or by finite differences (Haimes & Dannenhoffer, n.d.). A browser-based interface shows the parameters, the feature tree and the 3D geometry, and analysis frameworks built on ESP use the attributes to generate analysis inputs automatically.

CPACS, maintained by the German Aerospace Center, is an XML schema that describes aircraft, their components and their analysis data in a standardised hierarchy. Tools in a design workflow read and write one central CPACS file instead of exchanging data pairwise, and Burschyk et al. (2025) recently extended it with a system definition. TiGL, described by Siggel et al. (2019), constructs the geometry of a CPACS file, including wings lofted through airfoil sections, fuselages, ribs and spars, displays it and exports it to standard formats. OpenVSP provides parametric aircraft components with a graphical interface, a scripting interface and analysis-oriented outputs (OpenVSP development team, n.d.).

These tools are open, connected to analysis and widely used in aircraft design, and ESP's sensitivities and CPACS's shared vocabulary remain strengths that .mt does not match. Their limitations differ. ESP statements operate on an implicit stack of bodies, so which bodies an operation combines is determined by the order of execution rather than declared, branches and patterns are resolved during execution, interfaces of user-defined components carry no types or units, and there are no classes or inheritance. CPACS describes values rather than relations: a rib position is stored as a number, not as a function of the span, so design rules remain in the tools that write the file, and the meaning of each element is defined by the schema and by the TiGL code that interprets it. A new concept, such as a rib with lightening holes, therefore requires a change of the schema and of TiGL, and OpenVSP similarly fixes its component types. In terms of Table 2, ESP is open and exact (R1, R2), is not declarative or object-oriented (R3), and its structure and views are available in part (R4, R5). CPACS with TiGL is open, produces geometry through TiGL, can be read without execution because it is data, and shows its geometry alongside the XML, but its fixed vocabulary excludes R3 and R6. Both can be written by agents as text, without tools derived from contracts or verified edits (R7 in part).

### 2.3.5 Text-first and cloud CAD

Code-CAD libraries express models as programs. CadQuery and build123d are Python libraries on Open CASCADE that build boundary-representation solids through fluent or builder interfaces (CadQuery development team, n.d.; build123d development team, n.d.), and OpenSCAD uses a functional language for constructive solid geometry and exports tessellated meshes (OpenSCAD, n.d.). Models are plain text that can be versioned, reviewed, tested and packaged, and language models generate CadQuery code well enough for it to serve as a target of text-to-CAD research (Sun et al., 2025). KCL, the language of Zoo Design Studio, is a functional language in which interactive modelling operations are written back as code, so that code and 3D views stay synchronised, and Zoo uses it as the output of text-to-CAD generation (Zoo, n.d.). Onshape FeatureScript is the language in which Onshape's own features are written. Custom features declare typed parameters with units and bounds in precondition blocks and appear to users as ordinary feature dialogs (PTC Onshape, n.d.). FreeCAD stores a model as a graph of document objects with typed properties, including lengths with units, and expressions between them, and records interactive operations as Python (FreeCAD project, n.d.).

Together, these approaches establish text as a practical source of truth for CAD, and KCL and FreeCAD show that interactive editing and code can be kept consistent. Their shortcomings for the present purpose concern contracts and structure. In CadQuery, build123d and OpenSCAD, the interface of a reusable part is a function signature without declared units, domains, checks or output types, parts are combined by calls whose order and arguments are known only when the program runs, and evaluating a model means executing arbitrary code. OpenSCAD exports tessellated meshes rather than exact boundary representations. KCL is declarative but not object-oriented, and its geometry is evaluated by Zoo's proprietary engine. FeatureScript's preconditions come closest to .mt's contracts, but features run only within Onshape, and the body of a feature is a procedure whose geometric queries are resolved at regeneration. FreeCAD's document graph can be read from its file, but its references to topology are resolved by recomputation, and new object types must be programmed in Python or C++. None of these approaches turns a new function or feature into a discoverable, typed capability without publishing it as a package or library. In terms of Table 2, code-CAD is open and, except for OpenSCAD, exact, but does not meet R3, R4 or R6. KCL, FeatureScript and FreeCAD meet R3 and R4 at most in part, KCL fully meets R5, and none meets R6. All can be operated by agents through text or an application programming interface, but without tools derived from contracts or verified edits (R7 in part).

### 2.3.6 Visual programming

Grasshopper for Rhino and Dynamo for Revit and other Autodesk products represent geometry as dataflow graphs (Robert McNeel & Associates, n.d.; Autodesk, n.d.). Components with typed input and output parameters are wired on a canvas, the graph is re-evaluated when an input changes, and the result is previewed in the host's 3D view. Clusters and custom nodes encapsulate subgraphs, script components embed C# or Python, and plug-ins and packages extend the vocabulary. Dynamo also offers code blocks in its textual language DesignScript and can convert selected nodes into DesignScript.

Visual programming established node-based parametric modelling in architectural and engineering practice and is a widely used form of explicit, typed connection between geometric operations. Its limitations are its dependence on a host application and the lack of a textual model and of contracts. Grasshopper definitions are stored in a binary or XML format that is evaluated only within Rhino, and Dynamo's geometry library depends on Autodesk's kernel although its core is open source. Parameters carry types but no units, domains or checks, and embedded script components reintroduce code whose effect is known only when it runs, so the structure of a definition can be read only in part. Neither offers inheritance or replaceable components, and reuse relies on publishing clusters, packages and plug-ins. In terms of Table 2, both construct exact geometry (R2) and partly meet R3 to R5. Dynamo is partly open, while Grasshopper depends on Rhino (R1). Neither supports reuse without publishing (R6). Dynamo's JSON files and DesignScript can be written by agents, whereas Grasshopper definitions are edited essentially on the canvas (R7).

### 2.3.7 AI-native CAD generation

A growing body of work generates CAD models with language models. Khan et al. (2024) generate sequences of sketch and extrusion operations from text prompts written for different levels of expertise, language models fine-tuned on CAD code generate parametric models (Sun et al., 2025), Liu et al. (2025) combine several language-model agents for mechanical design in SolidWorks, and Chun et al. (2026) link design feature recognition with small language models to automate the preparation of simulation models. Earlier, Fougères and Ostrosi (2018) modelled geometric and topological entities as intelligent agents for feature modelling, and Bharadwaj and Starly (2022) built knowledge graphs from large CAD repositories to support retrieval.

These approaches lower the barrier to creating geometry and show that language models can produce valid construction sequences. They do not, however, change the model description: the generated output is a CAD sequence or a script in one of the formats discussed above and inherits its properties. Generation starts from text rather than from an existing model whose contracts constrain what may change, and knowledge graphs derived from CAD repositories must reconstruct structure from files after the fact. These approaches are therefore not assessed separately in Table 2, since their properties are those of their output format.

## 2.4 The remaining niche

Table 2 summarises the assessment of Section 2.3. Each requirement is met by some approach: Modelica and SysML v2 meet R1, R3, R4 and R5, ESP and code-CAD meet R1 and R2, and KCL meets R5. No approach meets all of them for exact geometry, and none fully meets R6 or R7. This is the niche addressed by .mt and LOOM.

| Approach | R1 Open | R2 Exact geometry | R3 Declarative OO, units | R4 Declared structure | R5 Synchronised views | R6 Reuse without curation | R7 Agent-native |
|---|---|---|---|---|---|---|---|
| KBE languages, HLP | Partial | Yes | Partial | No | Partial | No | Partial |
| HLCt and CAD-embedded KBE | No | Yes | Partial | No | Partial | No | Partial |
| Modelica | Yes | No | Yes | Yes | Yes | Partial | Partial |
| SysML v2 | Yes | No | Yes | Yes | Yes | Partial | Partial |
| Design languages | Partial | Via CAD | Partial | Partial | Partial | Partial | Partial |
| ESP | Yes | Yes | No | Partial | Partial | No | Partial |
| CPACS with TiGL | Yes | Via TiGL | No | Yes (data) | Partial | No | Partial |
| Code-CAD | Yes | Yes (CadQuery, build123d); No (OpenSCAD) | No | No | Partial | No | Partial |
| KCL | Partial | Yes | Partial | Partial | Yes | No | Partial |
| FeatureScript | No | Yes | Partial | No | Partial | No | Partial |
| FreeCAD | Yes | Yes | Partial | Partial | Partial | No | Partial |
| Grasshopper | No | Yes | Partial | Partial | Partial | No | No |
| Dynamo | Partial | Yes | Partial | Partial | Partial | No | Partial |
| .mt and LOOM | Yes | Yes | Yes | Yes | Yes | Yes | Yes |

Table 2. New architectures assessed against the requirements R1 to R7 (assessment by the author from the publications and documentation cited in Section 2.3).

# 3 The .mt language

## 3.1 Design principles

.mt adopts five structural principles from Modelica. (M1) A model is described by declarative classes rather than procedures. (M2) Classes are object-oriented and support inheritance and replaceable components. (M3) Ports and parameters are typed, with units, domains and default values. (M4) Classes are organised in libraries with namespaces. (M5) A single textual source is represented in several synchronised views, with the graphical layout stored as annotations.

.mt differs from Modelica in two respects. Connections are directed bindings rather than acausal equations, as the models are constructed rather than solved. Furthermore, in the first engineering application considered in this paper, the semantics of a class concerns the construction of exact geometry.

Building on these principles, .mt introduces four properties intended to support machine use. (D1) User-defined classes follow the same rules as library classes in an open vocabulary. (D2) Connections between instances are explicit and typed. (D3) The structure is declarative and can be analysed without execution, with access to the geometry kernel restricted to declared operations. (D4) Model changes are expressed as structured operations and verified before they are presented to the engineer.

LOOM implements .mt in Python using Open CASCADE (Open CASCADE SAS, n.d.) as its geometry kernel. The version evaluated in this work, LOOM 0.3.0-experiment.4, compiles 457 classes across its Standard Library and bundled project libraries and declares 56 native operations. Section 3.5 describes which of these operations are executable. Figure 2 provides an overview of LOOM.

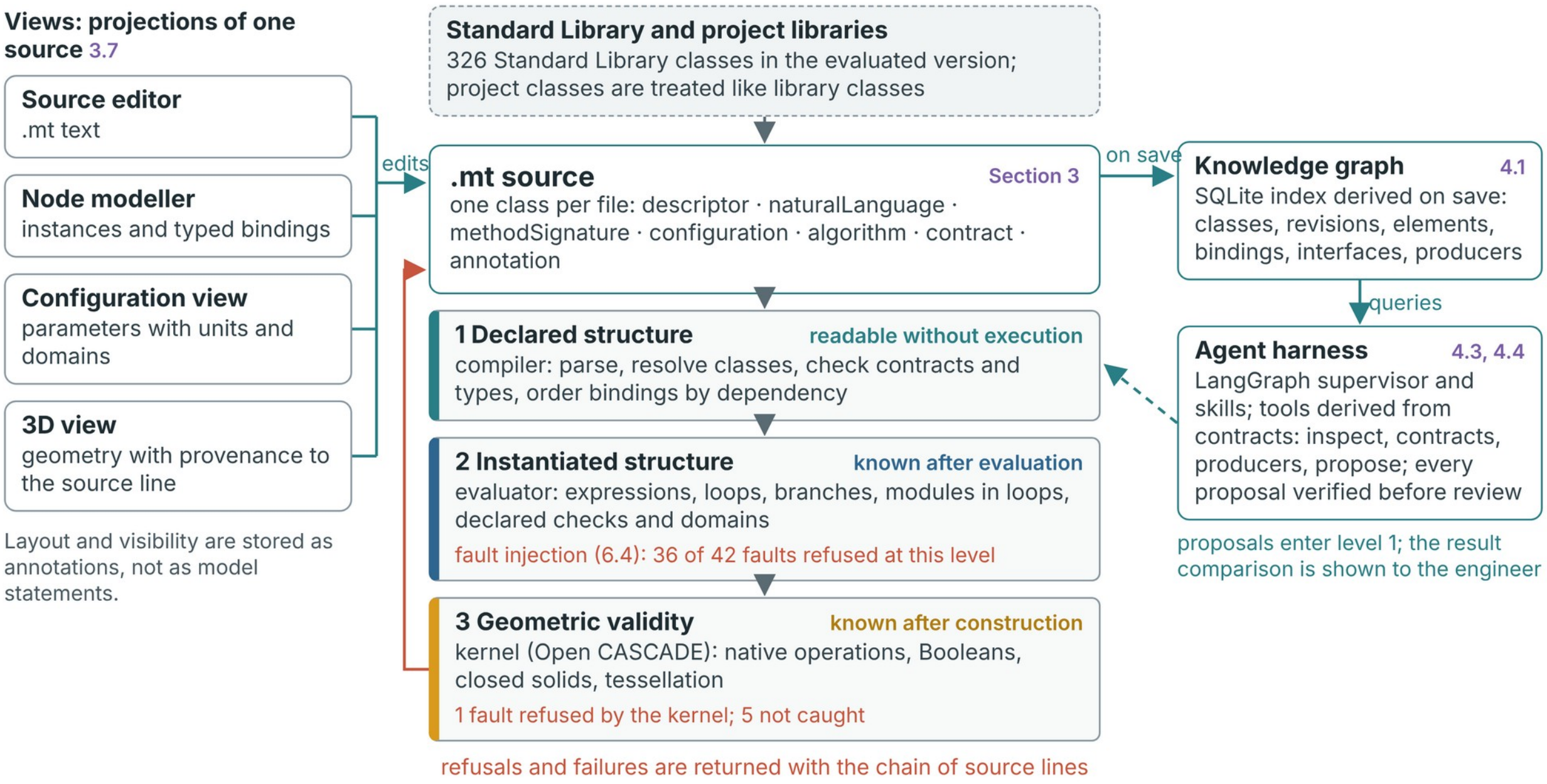

Figure 2. Architecture of LOOM, with the sections that describe each part. One .mt source is projected into four views and indexed into a knowledge graph. Information becomes available at three levels, and agent proposals pass through the same levels. The annotations show where the faults injected in Section 6.4 were caught.

## 3.2 Classes, contracts and units

Each .mt file declares one class, introduced in the source by the keyword MT, with its namespace determined by the folder path. A class that constructs geometry consists of up to five blocks. The descriptor specifies whether the class is used as a template or an instance. The naturalLanguage block contains a summary, aliases and domain concepts, which serve as catalogue metadata rather than executable rules. The methodSignature declares typed public inputs and outputs, each mapped through a source attribute to a configuration parameter or an algorithm result. The configuration defines parameters with their units, domains and default values, or marks them as required, and the algorithm contains the implementation. Interface classes instead declare a contract block (Section 3.3), and an annotation block stores the layout of the views (Section 3.7). Figure 3 shows the .mt definition of the wing rib used throughout the paper.

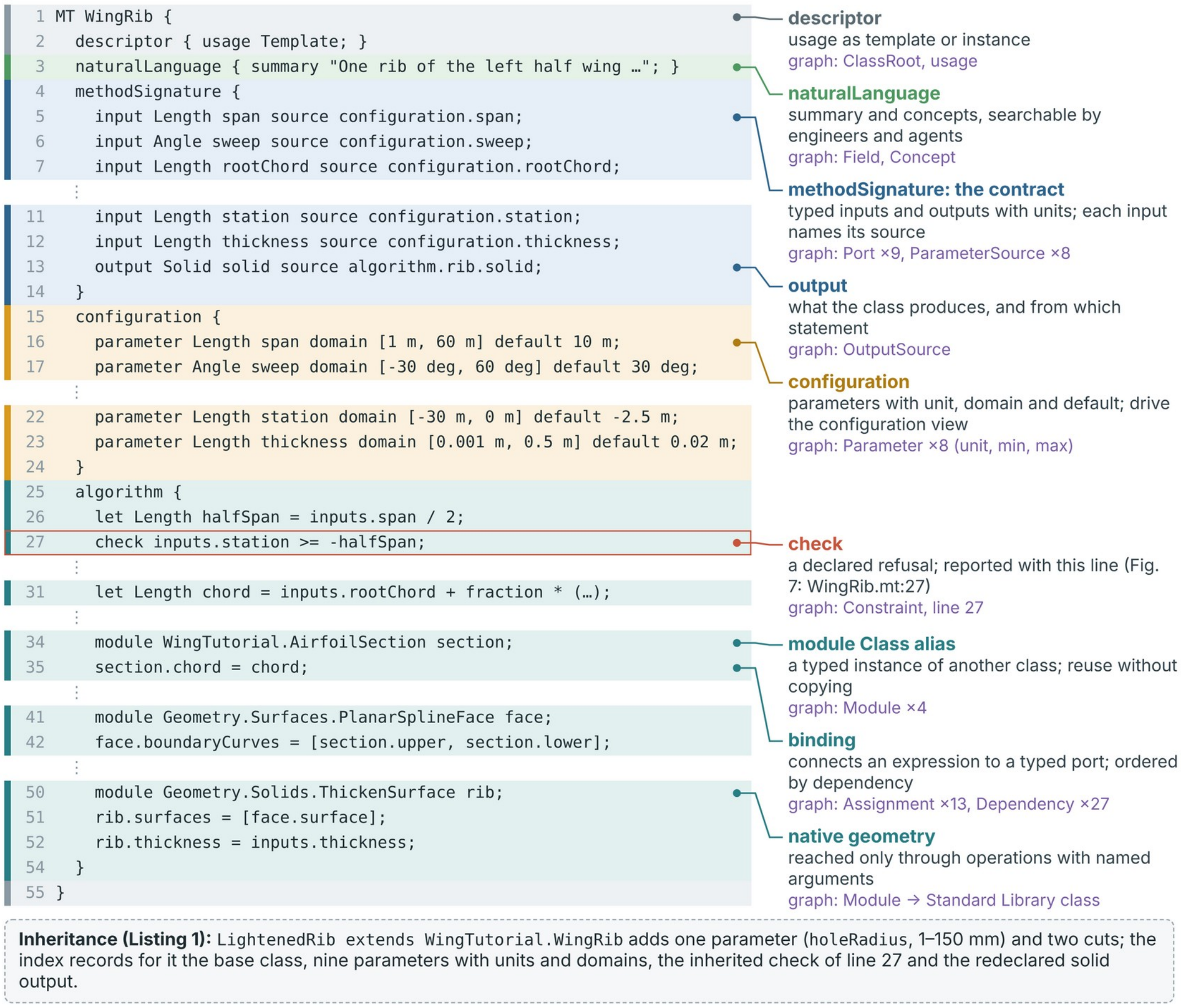

Figure 3. Anatomy of a .mt class, shown on the WingRib class of the wing tutorial with its line numbers. Each callout names a construct and the knowledge-graph elements it becomes. The check at line 27 refuses the proposal of Figure 7.

From the contract alone, an engineer, another class or an agent can determine the available inputs, their types and units, which have default values, what the class produces and which conditions must hold. The type system supports lengths and angles with units, dimensionless types such as Real, Ratio and Integer, Boolean and String values, and geometric types such as Point, Line, Plane, SplineCurve, ClosedProfile, Surface and Solid. It also supports ordered lists and records, generic classes with explicit type parameters, and typed method values that allow a class to receive another class as an argument (Section 3.4).

In the present implementation, units are limited to length (m, mm, cm, ft and in) and angle (deg and rad), with the compiler distinguishing between length, angle and dimensionless quantities. Parameters can be declared as required, inputs as optional, and geometric inputs have defined cardinalities. Before evaluation, a structure check verifies types, units, required bindings and the availability of referenced classes, reporting errors with their corresponding source lines. Parameter domains and declared checks are verified during evaluation. Contracts do not currently express tolerances or geometric constraints between instances.

## 3.3 Inheritance and replaceable components

A class can extend another class, inheriting its configuration, ports and algorithm, adding declarations and statements, and redirecting inherited outputs using redeclare output. Listing 1 shows LightenedRib, which extends WingRib and routes its solid output through two Boolean cuts. LightenedRib can be used wherever WingRib is expected, and all checks declared in WingRib remain applicable.

Variation points are defined using replaceable module with a default class. An interface class defines the contract of the replaceable slot through a method with typed inputs and outputs. Each implementation maps its own ports to this contract using implements (Listing 2). A subclass or a model using the class can select an alternative implementation using redeclare. The compiler verifies that the replacement implements the interface and that any additional inputs have default values. Replaceable slots can also be declared within loops and conditional branches, where the selected implementation applies to all instances generated at that slot.

Inheritance and redeclarations are resolved statically, allowing the class hierarchy, the interface of each replaceable slot and its selected implementation to be recorded without executing the model.

```
MT LightenedRib extends WingTutorial.WingRib {
  naturalLanguage {
    summary "Inherits the WingRib plate, then cuts two cylindrical lightening holes through
its thickness.";
    concepts { Language.Inheritance; Geometry.Solid; Engineering.WingRib; }
  }
  methodSignature {
    input Length holeRadius source configuration.holeRadius;
    redeclare output Solid solid source algorithm.secondCut.solid;
  }
  configuration {
    parameter Length holeRadius domain [0.001 m, 0.15 m] default 0.04 m;
  }
  algorithm {
    let List<Solid> cutters = [];
    for each holeFraction in [0.32, 0.57] {
      let Length holeX = leadingEdgeX + holeFraction * chord;
      ...
      module Geometry.Solids.Cylinder hole;
      hole.axis = axis.line;
      hole.radius = inputs.holeRadius;
      append hole.solid to cutters;
    }
    module Geometry.Boolean.BooleanDifference firstCut;
    firstCut.target = rib.solid;
    firstCut.tool = cutters[0];
    module Geometry.Boolean.BooleanDifference secondCut;
    secondCut.target = firstCut.solid;
    secondCut.tool = cutters[1];
  }
}
```

Listing 1. A new rib type defined by extension (abridged from WingTutorial/LightenedRib.mt).

```
// Geometry/01Interfaces/AirfoilSectionConstructor.mt
MT AirfoilSectionConstructor {
  descriptor { role Interface; }
  contract {
    interface Method section {
      input Length chord;
      input Length leadingEdgeX;
      input Length station;
      input Real upperStrength;
      input Real lowerStrength;
      output SplineCurve upper;
      output SplineCurve lower;
    }
  }
}

// WingTutorial/WingSkin.mt: two slots whose default class implements the interface
replaceable module WingTutorial.AirfoilSection root;
replaceable module WingTutorial.AirfoilSection tip;

// WingTutorial/ThinWingSkin.mt: a subclass selects another implementation
MT ThinWingSkin extends WingTutorial.WingSkin {
  ...
  algorithm {
    redeclare root = WingTutorial.ThinAirfoilSection;
    redeclare tip = WingTutorial.ThinAirfoilSection;
  }
}
```

Listing 2. An interface class, two replaceable slots and a subclass that redeclares them (abridged).

### 3.4 Explicit connections and algorithm semantics

The algorithm block combines declared instances with ordered statements. An instance is declared using module Class alias, and a binding such as rib.station = … assigns an expression to one of its typed ports. Bindings are resolved according to their dependencies, regardless of their textual order, while statements such as let, check, if, for each and append are evaluated in the order in which they are written. A planner schedules both and rejects dependency cycles. Instances declared inside loops are created for each item in the loop, while those declared inside conditional branches are created only when the corresponding branch is selected. Both branches and loop bodies are type-checked even if they are not executed.

Expressions support numbers with units, references, arithmetic and comparisons, conditional expressions, list and record literals, list comprehensions, indexing and a limited set of checked functions, including range, count, distinct, indexOf, sin and cos. Generic classes take explicit type parameters, and a class can receive another class as a typed method value. For example, the Standard Library's Loop<T, R> applies a supplied method to each item in a list, allowing higher-order modelling patterns to be expressed directly in .mt without resorting to a host language. Listing 3 shows a configurator that places a configurable number of ribs and is compiled and evaluated in LOOM.

Every connection is expressed as a named binding to a typed port, rather than through object paths resolved at runtime, as in KBE languages, or implicit stack operands, as in feature scripts.

```
algorithm {
  let Length halfSpan = inputs.span / 2;
  let List<Solid> ribs = [];
  for each k in range(inputs.ribCount) {
    module WingTutorial.WingRib rib;
    rib.span = inputs.span;
    rib.sweep = inputs.sweep;
    ...
    rib.station = 0 m - (k + 1) / (inputs.ribCount + 1) * halfSpan;
    append rib.solid to ribs;
  }
}
```

Listing 3. A rib configurator (abridged).

### 3.5 Declared execution and geometry

Native geometry is accessed only through explicit operations with named arguments, whose port types are checked against a contract table in the implementation. Each operation has a declared execution status. Of the 56 operations declared in the evaluated version, 7 are evaluated directly by LOOM (points, lines, planes and grouping), 30 through Open CASCADE, 3 are partially implemented, 3 are evaluated as collection compositions and 13 are definition-only. The latter include guided lofts, volume splitting and profile projection.

The kernel-backed operations include polylines, interpolated, Bézier and trimmed splines and arcs, as well as ruled, lofted, section-lofted, swept, planar, spline-bounded, Bézier and bilinear surfaces. They also include closed polygon profiles, closed-surface and thickened solids, extrusions, spheres and cylinders, clipping by a plane, scaling and placement in frames, and Boolean union, intersection and difference. A definition-only class can be declared, connected, type-checked and indexed, but cannot be evaluated.

Since expressions are restricted to the forms described in Section 3.4, a .mt model, including one proposed by an agent, can be compiled and evaluated without executing arbitrary code. This does not guarantee that the evaluation succeeds or produces valid geometry, which can only be established during kernel execution (Section 4.4).

### 3.6 Open vocabulary and libraries

Classes are organised in a Standard Library and in project libraries, with namespaces determined by their folder paths. The compiler, views, knowledge graph and agent harness make no distinction between user-defined classes and library classes. When an engineer defines a class such as LightenedRib, its contract is checked, its node and configuration views are generated, and its inheritance relation and checks are recorded in the knowledge graph. The agent can then find, read and instantiate the class. This differs from fixed vocabularies such as CPACS, where these guarantees are limited to concepts defined in the schema, and from KBE and code-CAD, where new concepts can be introduced without requiring their contracts to be explicitly declared.

In the current implementation, this openness applies to classes but not to data types. Record types used in configurations, such as the frames and settings of the wing chain, the joint records of the robot and the override records of the fixtures, are defined in the implementation rather than in .mt. Introducing a new record type therefore still requires changes to LOOM.

### 3.7 One source, several views

The source editor, node modeller, configuration view and 3D view are generated from the same .mt source. Changes made in any view are reflected in the source as an unsaved draft and written to disk upon saving. As in Modelica, node positions and visibility are stored as annotations rather than as part of the model state. Instances are identified by their declared names, items generated in loops by their position in the ordered result, and results by their output port and index. These identifiers are independent of the view in which the model is edited. Since .mt files are plain text and can be placed under version control, every change, including an accepted agent proposal, can be reviewed as a source code difference. Engineers access the model through source, nodes, configurations and geometry, while machines access the same declared structure through the knowledge graph and its associated tools. Figure 4 shows the four views of the same model.

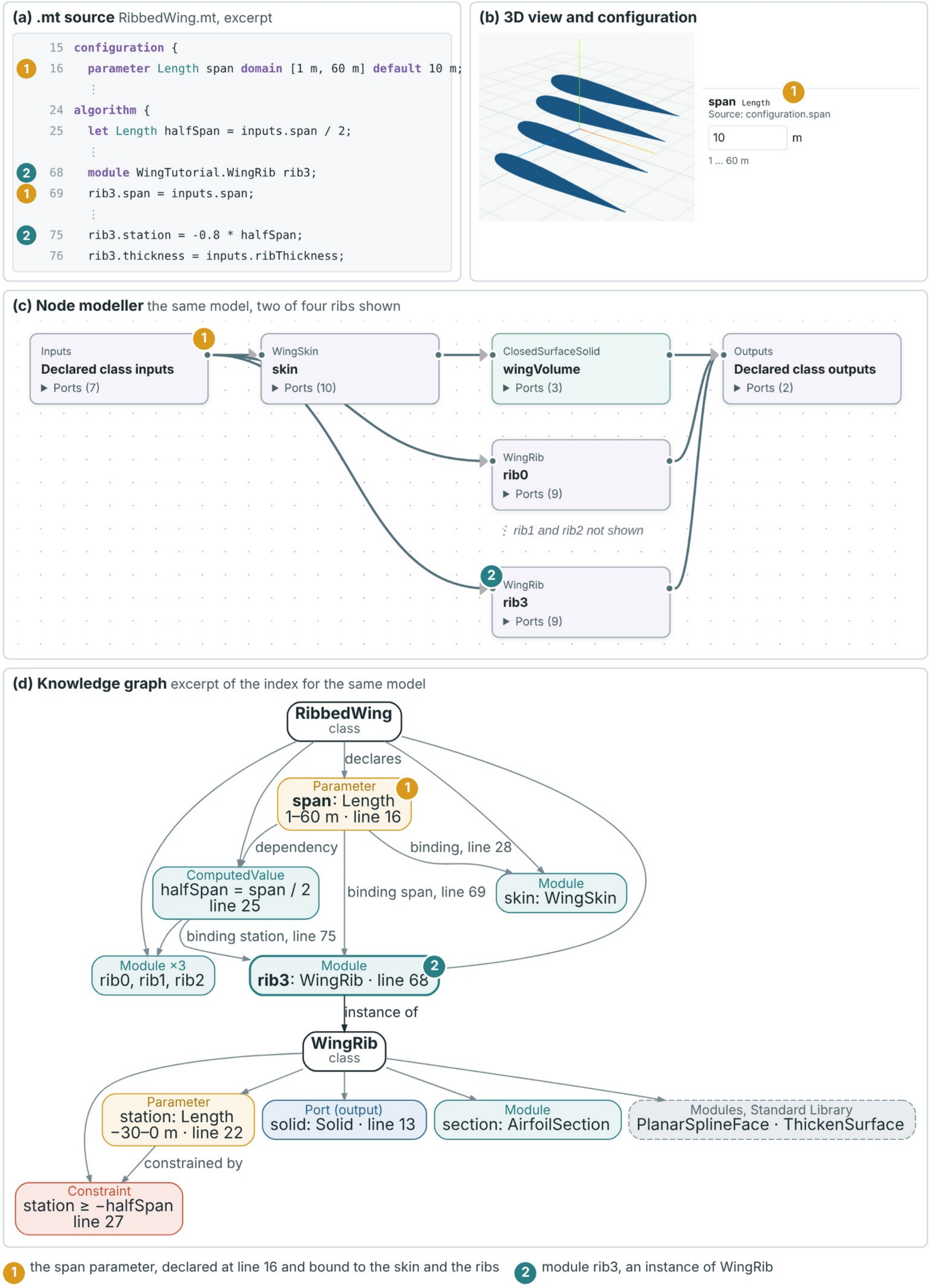

Figure 4. Four views of one .mt source, the ribbed wing of the tutorial: (a) source, (b) 3D view and configuration, (c) node modeller, with two of the four ribs, and (d) an excerpt of the knowledge graph drawn from the index. Markers 1 and 2 follow the span parameter and the module rib3 through the views.

# 4 Knowledge graph and agent harness

## 4.1 From .mt to a knowledge graph

The declarative structure of a .mt model enables an almost one-to-one mapping to a knowledge graph (Table 3). When a file is saved, LOOM parses its contents into a project-specific index of classes, revisions with source hashes, elements and bindings. Since the index is derived directly from the source and can be rebuilt, it avoids inconsistencies associated with separately maintained knowledge representations. Every indexed fact is traceable to its corresponding line in the .mt source. For the rib of Listing 1, for example, the index records the base class, nine parameters with their units and domains, among them a hole radius of 1 to 150 mm, the inherited station check and the solid output, each with its source line. Conditional alternatives are recorded together with their respective branches, while modules declared within loops are indexed once as templates for the instances generated during evaluation. The number of instances is therefore determined only at evaluation time. Extracting equivalent relationships from a conventional geometry script would typically require program execution and instrumentation, while information such as units, parameter domains, declared checks and inheritance relationships may remain implicit or unavailable. Knowledge graphs for design reuse are otherwise typically built after the fact, from completed designs (Jia et al., 2025). Figure 5 illustrates the subset of the knowledge graph representing inheritance, interfaces and replaceable slots in the aircraft configurator presented in Case 1.

| .mt construct | Knowledge-graph element |
| --- | --- |
| Class, interface class | Concept |
| extends | Subclass relation |
| Replaceable component and its interface; redeclare | Variation point and admissible concepts; chosen concept |
| concepts in naturalLanguage | Link to a domain vocabulary |
| Instance | Individual, with part-of relation to its enclosing class |
| Typed port with unit, domain and default | Property with value constraints |
| Binding | Typed relation between instances, with its expression |
| check | Constraint |
| Operation and execution support | Capability annotation |
| implements | Realisation of an interface by a class |
| Conditional branch; loop | Context of declared alternatives and of repeated instances |

Table 3. Mapping from .mt constructs to knowledge-graph elements.

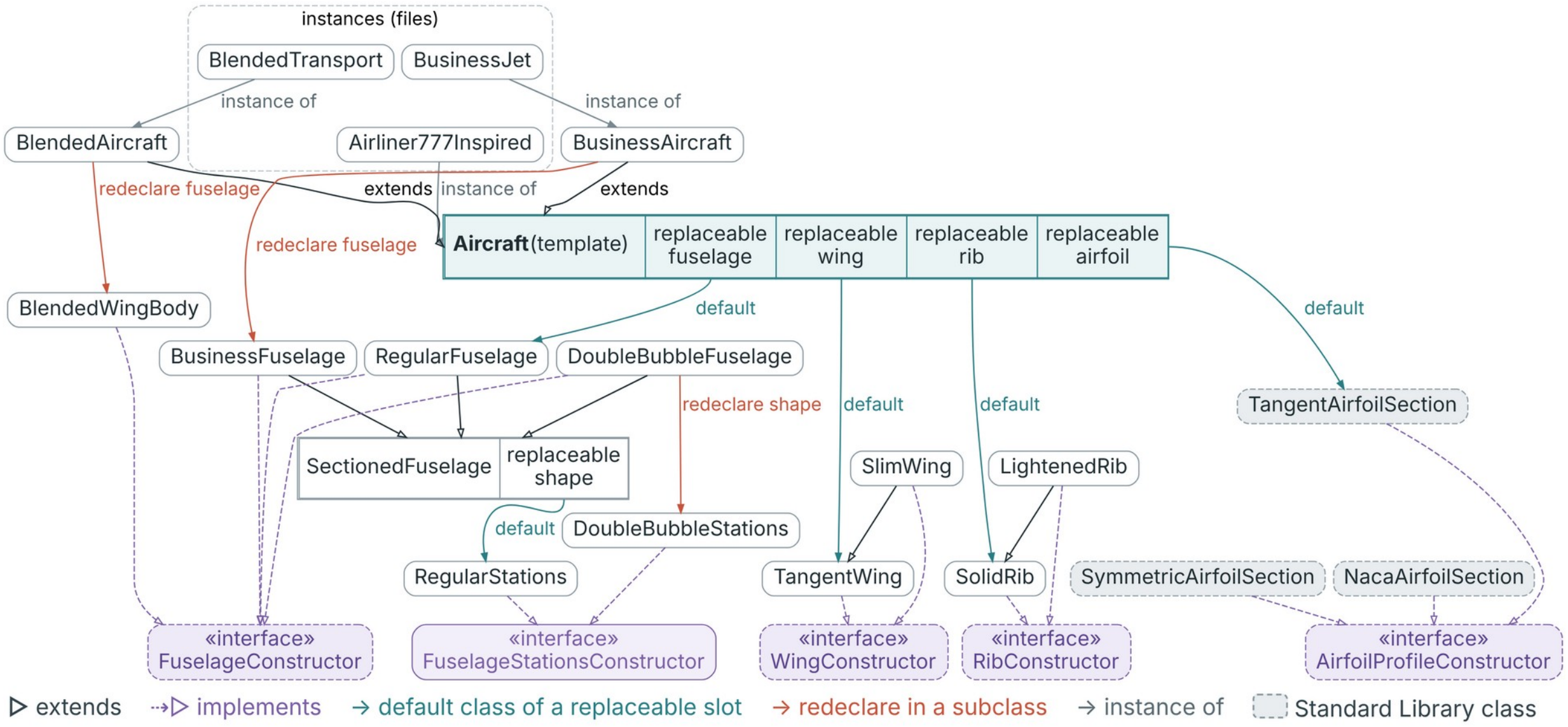

Figure 5. Declared structure of the aircraft configurator of Case 1, extracted without evaluation. Standard Library classes have dashed borders. The interfaces of all four slots and all airfoil candidates belong to the library. Some slots and all modules that are not replaceable are omitted.

## 4.2 Zero-curation reuse

In most engineering environments, making design knowledge reusable requires additional effort, such as publishing packages, defining ontologies, tagging templates or curating libraries. In LOOM, this is achieved by simply saving a .mt class. The class becomes discoverable by type, interface and concept, its contract is accessible through the source, node and configuration views as well as the knowledge graph, and both engineers and agents can instantiate it with validated inputs. Each new class therefore extends the reusable knowledge of the organisation without requiring separately maintained metadata. Whether this approach increases the extent and correctness of reuse is investigated in Section 6.3.

## 4.3 LOOM as an agent harness

The agent harness is implemented in LangGraph (LangChain, n.d.) as a supervisor coordinating a set of skills in an iterative loop. Its tools are derived from the model structure rather than from a CAD interface. They enable the agent to inspect the current model, retrieve the contracts of up to eight classes per call, identify classes that produce a given type, recognise groups of repeated instances, plan constructions, identify incomplete geometry, request clarification and propose model edits. Since every saved class is described by its contract, newly introduced classes become discoverable, interpretable and usable by the agent through the existing tools, without additional development or manual curation.

Model edits are expressed as structured data rather than .mt source code, eliminating the need for the agent to have encountered the .mt syntax during training. An edit specifies which instances to remove or add, including their classes and bindings, as well as redeclarations, parameter values and additional outputs. All tools except the proposal tool are read-only, and even the proposal tool does not write directly to disk. To bound computational effort, the supervisor is limited to eight rounds of at most eight tool calls each, with a maximum of twenty skill calls per user message. Local models are served through Ollama, while external models can be accessed through a self-contained context package, with their proposed edits subject to the same verification process. Figure 6 illustrates the agent harness and its execution loop.

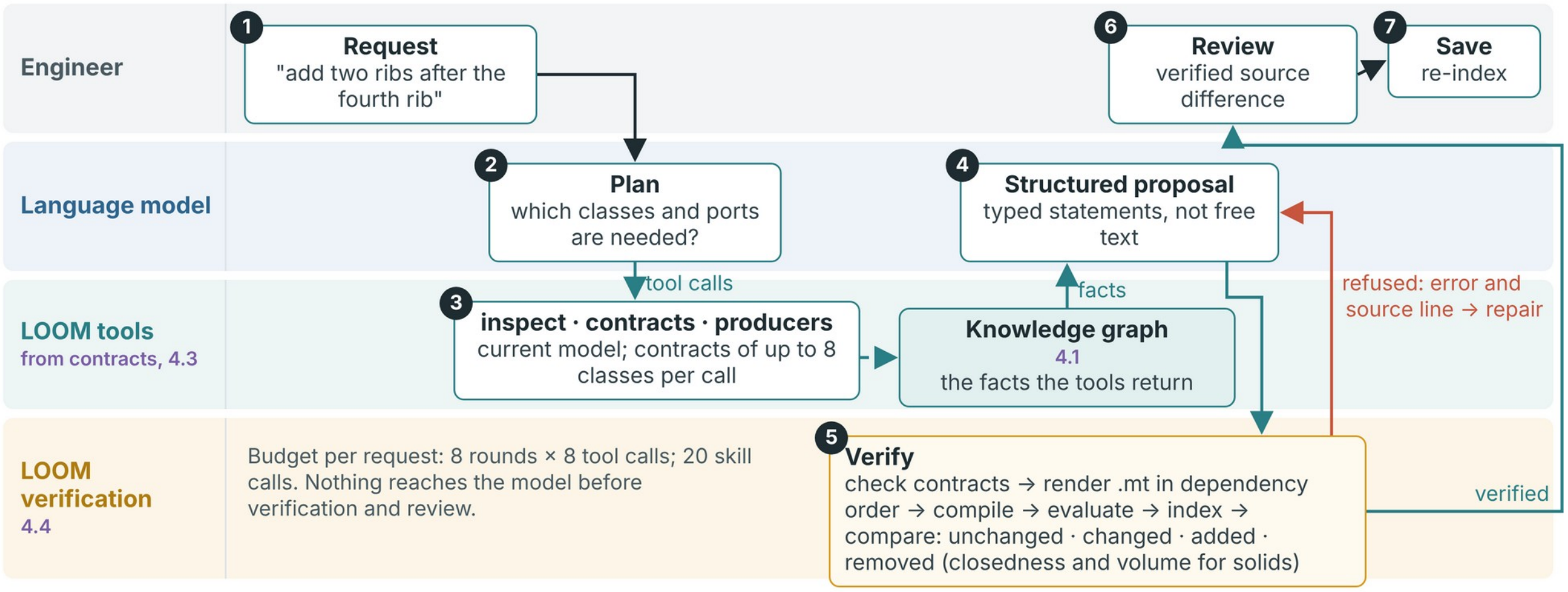

Figure 6. The agent loop, numbered in the order of a request. Tools derived from contracts answer from the knowledge graph (Sections 4.1 and 4.3). LOOM verifies every proposal (Section 4.4), returns refusals with their source lines for repair and shows only verified differences to the engineer.

## 4.4 Verification and review

A proposed edit is first checked against the contracts of the classes it uses and then translated into .mt source code, with statements ordered according to their dependencies. The resulting model is compiled, evaluated and indexed, and its outputs are compared with those of the current model. Each output is classified as unchanged, changed, added or removed, with solid geometry additionally assessed for closedness and volume. A solid is classified as unchanged when its volume agrees within a relative tolerance of $10^{-9}$ and its bounding box agrees within 0.1 mm. The saved source remains unmodified until the engineer accepts the proposed changes. If any verification step fails, the corresponding error is returned to the agent, allowing it to revise its proposal.

In a recorded example, a request to add two ribs after the fourth rib, continuing the existing stations at −0.2, −0.4, −0.6 and −0.8 of the half-span, led a 27-billion-parameter local model to propose stations at −1.0 and −1.2. The proposal was rejected during verification because it violated the station check declared in WingRib. In response, the model proposed stations at −0.9 and −1.0, resulting in two new closed solids and five unchanged outputs, and provided an explanation for the deviation from the original spacing pattern. The engineer was presented with the source code differences before deciding whether to accept the proposal (Figure 7, replayed in LOOM).

Verification also identifies geometric failures that are not anticipated by declared checks. For example, a LightenedRib with a hole radius of 0.15 m satisfies the declared parameter domain, yet the hole exceeds the depth of the airfoil at its specified position. Consequently, the geometric kernel fails to retain a single solid after the first Boolean difference. The failure is traced to line 35 of LightenedRib.mt after 19 geometric operations. While individual parameter domains constrain admissible values, they do not capture geometric feasibility arising from interactions between multiple parameters. Such failures, unless addressed by additional declared checks, can only be identified through evaluation, motivating the evaluation of every proposal before it is presented to the engineer.

Conversely, a rib whose upper and lower curve strengths are set at opposite extremes of their respective domains satisfies all declared checks and produces a closed solid, despite its profile lying almost entirely below the chord line. These examples illustrate an important distinction between validity and engineering adequacy. Verification establishes compliance with declared contracts and evaluated geometric validity, but does not by itself guarantee structural adequacy, manufacturability or agreement with the engineer's intent.

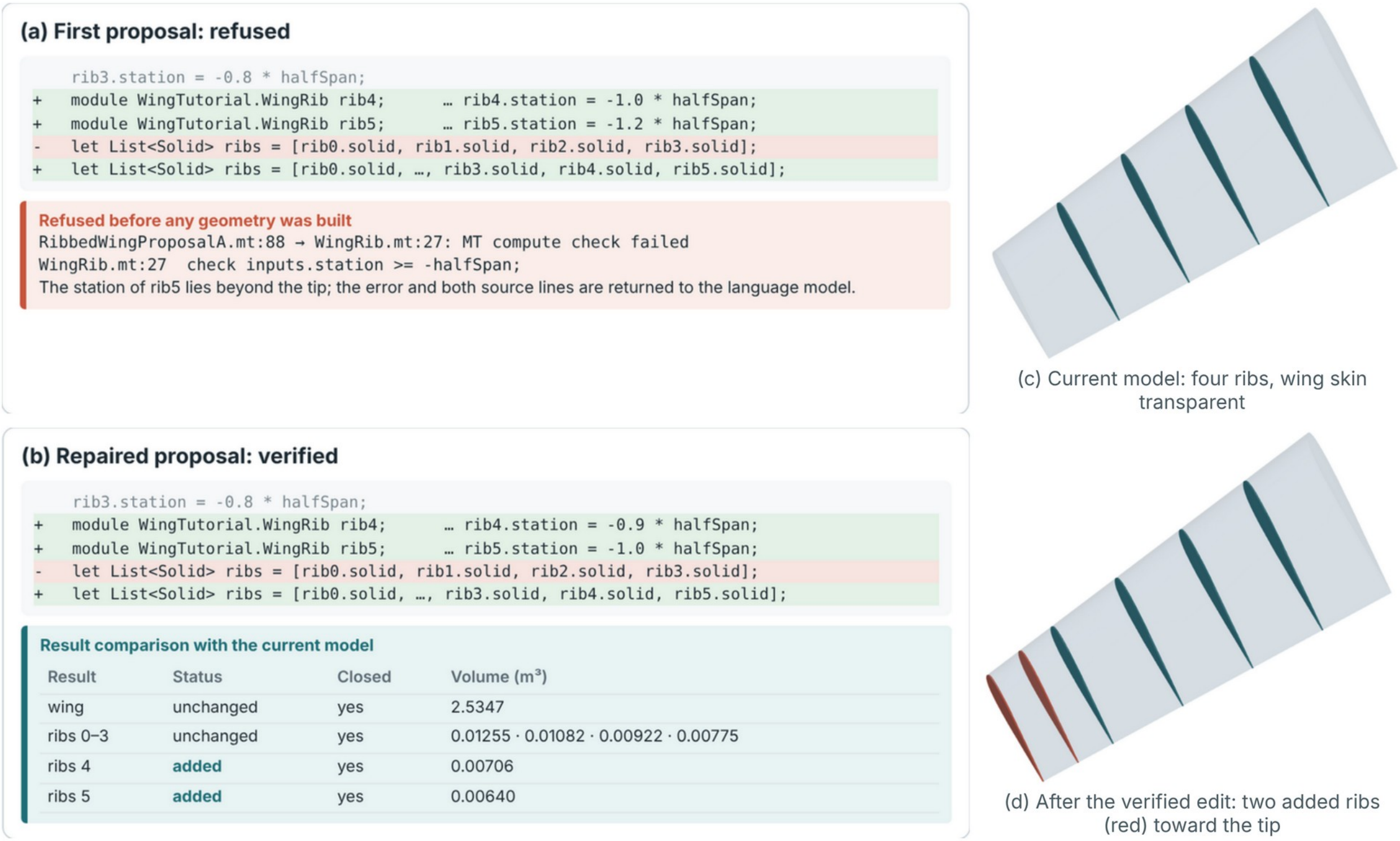

| Result | Status | Closed | Volume ($m^3$) |
| --- | --- | --- | --- |
| wing | unchanged | yes | 2.5347 |
| ribs 0–3 | unchanged | yes | 0.01255 · 0.01082 · 0.00922 · 0.00775 |
| ribs 4 | **added** | yes | 0.00706 |
| ribs 5 | **added** | yes | 0.00640 |

Figure 7. Verification of the recorded example, replayed in LOOM. (a) The first proposal is refused by the check at line 27 of WingRib. (b) The repaired proposal is evaluated and compared with the current model. (c, d) The model before and after the verified edit.

## 4.5 From fixed procedures to planned routes

Declaring knowledge rather than procedures changes how repetitive tasks are automated. In the template-based framework of Section 1.2, each function of the automation is code that its author writes and maintains, and published fixture automation follows the same pattern: a toolbox in Visual Basic leads the user through the experts’ configuration sequence against the programming interfaces of CATIA and Excel (Johansson, 2019; Case 2). Table 4 compares these functions with their counterparts in LOOM: each is either a declaration in .mt or a generic service of LOOM that every class receives without further work.

| Template-based framework | What it does | In LOOM |
| --- | --- | --- |
| add_part | Adds an empty part for a new instance | One module declaration |
| copy_from_part, paste_ | Copies the reference geometry into the new part | Nothing to copy: the class is reused |
| instantiate_ (PowerCopy) | Rebuilds the template | The class body is evaluated with new bindings |
| PutInputData(name, ...) | Wires inputs by name strings at run time | Typed bindings, checked when the model is compiled |
| ADDGUI | Adds a control per instance to a dialog | Configuration view generated from the contract |
| update_part | Sets a position parameter | Configuration parameter with unit and domain |
| del_part | Removes instances (left unfinished) | Removal of instances in a verified edit |

Table 4. Functions of a representative template-based automation framework in CATIA V5 and VB.NET and their counterparts in LOOM, which are declarations in .mt or generic services.

A procedure is written for a specific task, whereas the same set of classes in a knowledge graph can be used to address different tasks. In the pilot study of Section 6.3, four requests were given for the wing model: increasing the number of ribs to nine, adding two ribs after a given rib, composing a ribbed wing and adding a spar. For each request, the agent identified a different route through the available classes using the same set of tools. These involved the rib class and its station check, the skin and solid classes, and the plane, plate and solid-between-planes classes (Figure 8). None of these routes had been defined beforehand, and all proposals underwent the same compilation, evaluation and comparison before being presented to the engineer. The language model proposes, and LOOM verifies. As engineers introduce new classes during their regular modelling work, they also extend the range of tasks that can potentially be automated without developing additional automation procedures.

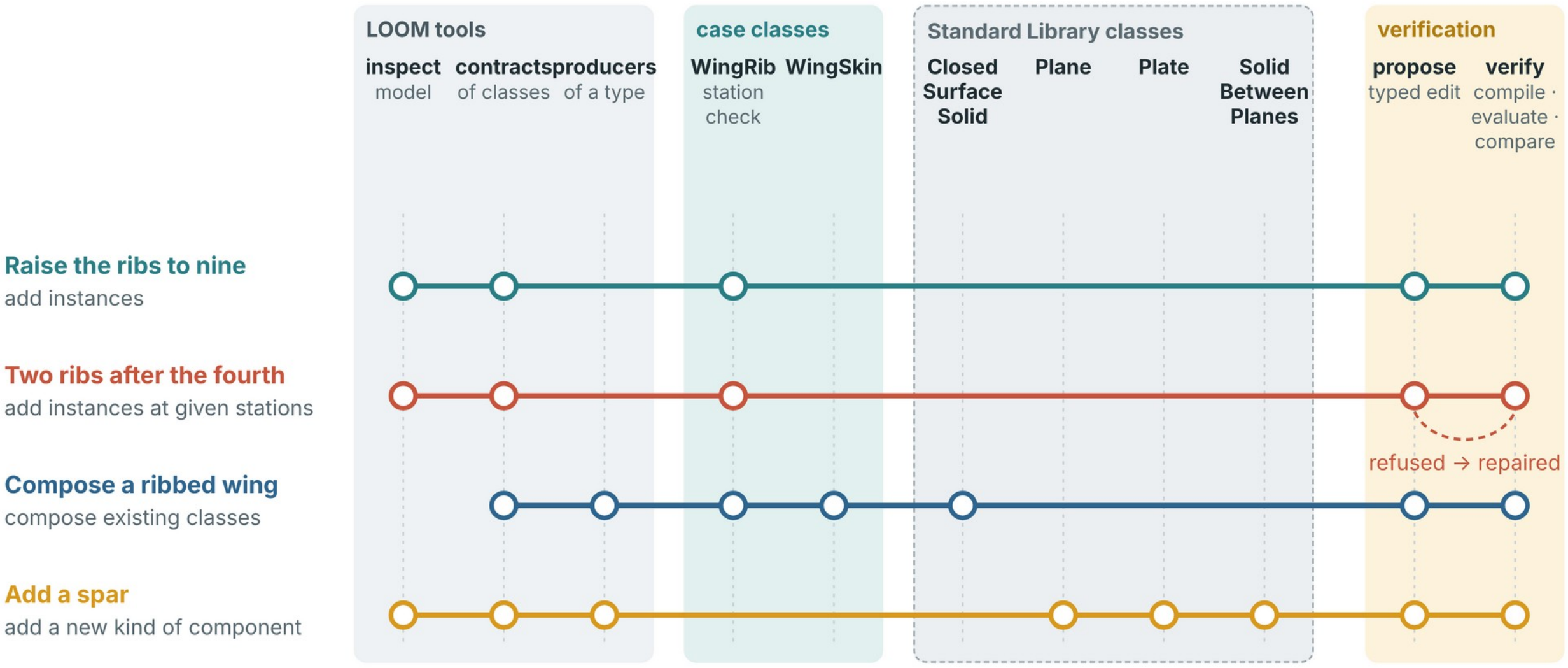

Figure 8. Tools and classes used for the four wing requests of the pilot (Section 6.3, Table 9), with the kind of change each request asks for. None of the routes was written in advance. The order of calls is simplified.

# 5 Case studies

The language is evaluated on its first application, exact geometry, in four cases from different domains (Table 5). They were chosen so that each exercises a different part of the language, has a reference against which it can be compared, and goes beyond the wing used as the running example in Sections 3 and 4. All geometry is conceptual: dimensions taken from published sources are identified as such, and structural adequacy, manufacturability and other disciplinary properties are not assessed here.

| Case | Domain | Models | .mt lines | Object-oriented declarations | Solids | Time | Comparison |
| --- | --- | --- | --- | --- | --- | --- | --- |
| 1 Aircraft configurator | Aerospace | Airliner, business jet and blended-wing-body transport from one Aircraft class | 1,047 | 8 extends, 11 replaceable, 10 implements | 138 / 90 / 92 | 16–34 s | La Rocca and van Tooren (2008); CPACS with TiGL; Amadori et al. (2012) |
| 2 Body-in-white fixtures | Automotive production | Floor, body-side and rail welding fixtures | 359 + 620 | 7 interfaces, 7 replaceable slots, factories as typed methods | 54 / 52 / 42 | 0.6–3.7 s | CAD toolbox for fixture configuration (Johansson, 2019); evolutionary search of welding fixtures (Arnaoutis et al., 2023) |
| 3 Modular robot | Robotics | Four- to seven-axis modular robot; five commercial robots | 143 + 1,213 | 5 interfaces, 20 implements | 19 / 20 | 6–9 s | Tarkian et al. (2012); published robot data (Universal Robots, n.d.) |
| 4 Sloped roof | Architecture | Truss class reused in a roof of five trusses | 187 | Class reuse | 17 / 85 | 0.3–1.4 s | Grasshopper reference definitions (Robert McNeel & Associates, n.d.) |

Table 5. Cases, models and comparisons. The .mt lines count the project and, after the plus sign, the Standard Library classes written for the case. Solids and evaluation times, including tessellation, refer to the nominal models on a two-core virtual machine (Intel Core i7-14700KF host).

## 5.1 Case 1: Aircraft configurator

One Aircraft class with eight main parameters and four replaceable components, for the fuselage, the wing, the rib and the airfoil, is reused by three presets: an airliner with the length and span of the Boeing 777-300ER (73.9 m and 64.8 m) (Boeing, n.d.), a business jet with those of the Gulfstream G650ER (30.4 m and 30.35 m) (Gulfstream, n.d.), and a blended-wing-body transport of 24 m length and 50 m span inspired by NASA's X-48 configuration (NASA, n.d.). Besides the outer surfaces, the classes construct fuselage frames as open rings cut from the selected body, L-section longerons and stringers, two-spar wings with tapered webs and flanges whose depth is sampled from the actual airfoil, tail ribs and spars, and nacelles with a through passage. The presets evaluate to 138, 90 and 92 closed solids. The airfoil is selected through an AirfoilProfileConstructor interface that the wings, the spar sampling and the outer sections of the blended centre-body share, so that redeclaring it from tangent splines to a NACA section changes all of them consistently. Chords, diameters and member sizes are chosen approximations, not manufacturer data. Figure 9 shows the three presets.

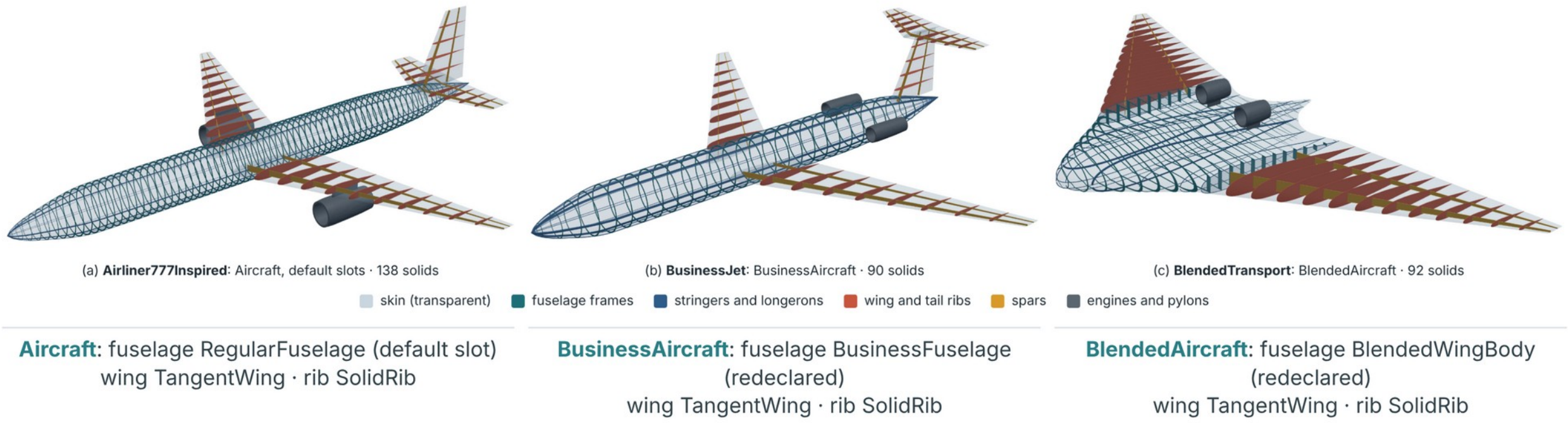

Figure 9. Case 1: three aircraft from one Aircraft template, with the classes that fill their slots. BusinessAircraft and BlendedAircraft extend Aircraft and redeclare the fuselage (Figure 5). Skins are transparent to show the structure.

The case tests whether inheritance, replaceable components and interfaces carry a configurator of realistic size (RQ1) and provides the largest model for the agent (RQ2) and for performance. It is compared with the High Level Primitives and Multi-Model Generator of La Rocca and van Tooren (2008), which pursue the same goal of composing aircraft configurations from reusable classes, with CPACS and TiGL as a fixed-vocabulary alternative, and, for robustness over the design space, with the template-based models of Amadori et al. (2012).

## 5.2 Case 2: Body-in-white welding fixtures

Three demonstrators configure welding fixtures for a formed tunnel floor, an upright body-side inner panel and a kinked longitudinal rail (10, 10 and 7 units, with 54, 52 and 42 closed solids), on representative geometry authored in .mt rather than OEM data. Product classes publish contact frames, and one shared fixture assembly places support, locator and clamp units at those frames and derives pedestals, feet and base from the product dimensions, so that a change of dimension regenerates the fixture. Units are created by factories passed as typed method values, and only factories that declare the required interface are offered: a clamp factory is not offered for a locator slot although its ports match. Open and closed states belong to the same model, and acceptance tests compute exact common volumes between product and units, and between units, in both states (Figure 10).

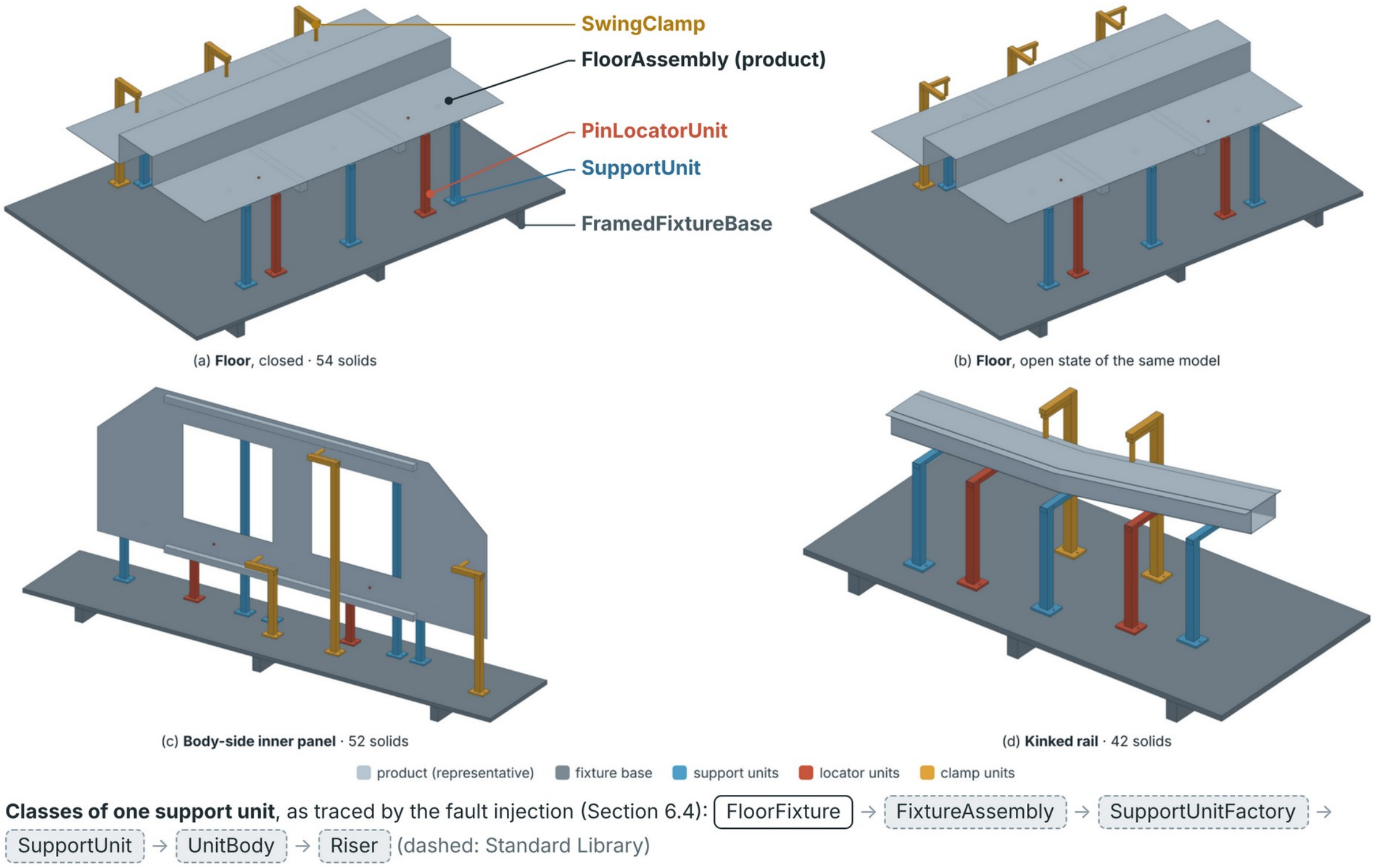

Figure 10. Case 2: welding fixtures built from one fixture assembly and one unit library. (a, b) Floor fixture closed and open, with the classes of its main parts. (c) Body-side inner panel. (d) Kinked rail. The strip below gives the classes of one support unit.

The case tests the reuse of one unit library across three products (RQ1) and interface-based eligibility as a safety property for agents (RQ2). Published fixture automation keeps this knowledge elsewhere. In the CATIA toolbox of Johansson et al. (2017) and Johansson (2019), the link between part and fixture is a naming convention (Z1, Z2, …) that the user must follow and the procedure must search for, and the holder library is coded into the application. Arnaoutis et al. (2023) describe welding fixtures as standardised assemblies with a few parameters each and search that space with an evolutionary algorithm through a commercial CAD system. In .mt the convention becomes the declared contract: contact frames are typed outputs of the product classes, units implement declared interfaces, and a new unit type is added by declaring a class. Such a declared configuration space could serve as the evaluation model of a search like that of Arnaoutis et al., but .mt itself configures and checks rather than searches. The comparison is qualitative, and locating rank, clamping forces, sheet-metal deformation, swept motion and layout synthesis are outside the case.

## 5.3 Case 3: Modular industrial robot

A modular robot configurator generates serial robots with four to seven revolute joints. Each joint selects an actuator, either a Harmonic Drive FHA-17C, FHA-25C or FHA-14C Mini whose external seat dimensions are taken from the manufacturer's drawings (Harmonic Drive, n.d.), and a link construction, a straight or an offset hollow link, that adapts its output flange and receiving housing to the actuators on either side. A second model builds five commercial robots, the UR8 Long, UR15, UR18, UR20 and UR30, from the published Denavit–Hartenberg parameters and the base and tool dimensions of the data sheets (Universal Robots, n.d.). Its joint envelopes are conceptual. Actuators and links can be selected only if they declare the actuator or link interface, and combinations that cannot be built are refused. Figure 11 shows three of the presets and three modular configurations.

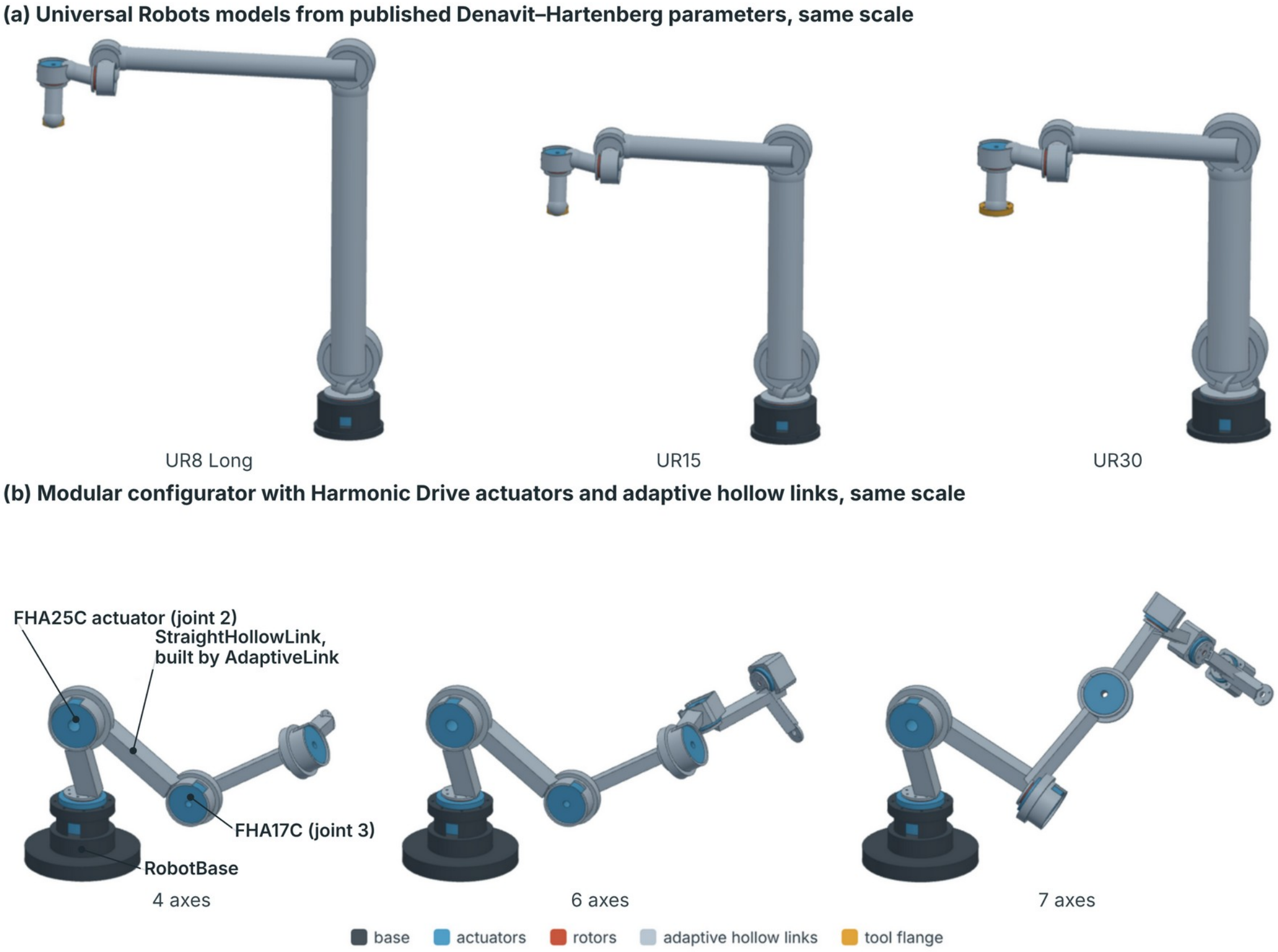

Figure 11. Case 3. (a) Universal Robots UR8 Long, UR15 and UR30 from published Denavit–Hartenberg parameters. (b) The modular configurator with four, six and seven axes, with the classes of the four-axis robot. Each row is drawn at one scale, and joint envelopes and links are conceptual.

The case follows the adaptive-link principle of the modular robot studied by Tarkian et al. (2012) with high-level CAD templates, in which link geometry adapts to the selected actuators, and allows a quantitative check against published data (RQ1). It also tests selection from supplier catalogues through interfaces (RQ2) and the refusal of infeasible configurations (RQ3).

## 5.4 Case 4: Sloped roof

Two projects adapt reference definitions from the Grasshopper tutorials, the simple truss and the sloped roof (Robert McNeel & Associates, n.d.). A truss class divides a baseline into runs, selects alternating joints and connects them into bottom, top and web members with spherical joints. A roof class reuses the truss class five times with a declared height law and connects corresponding joints of neighbouring trusses. When the 5 × 17 layout of joints is transposed into 17 rows of five, every joint keeps its identity. The nominal truss and roof evaluate to 17 and 85 closed solids. Figure 12 shows the truss and the roof.

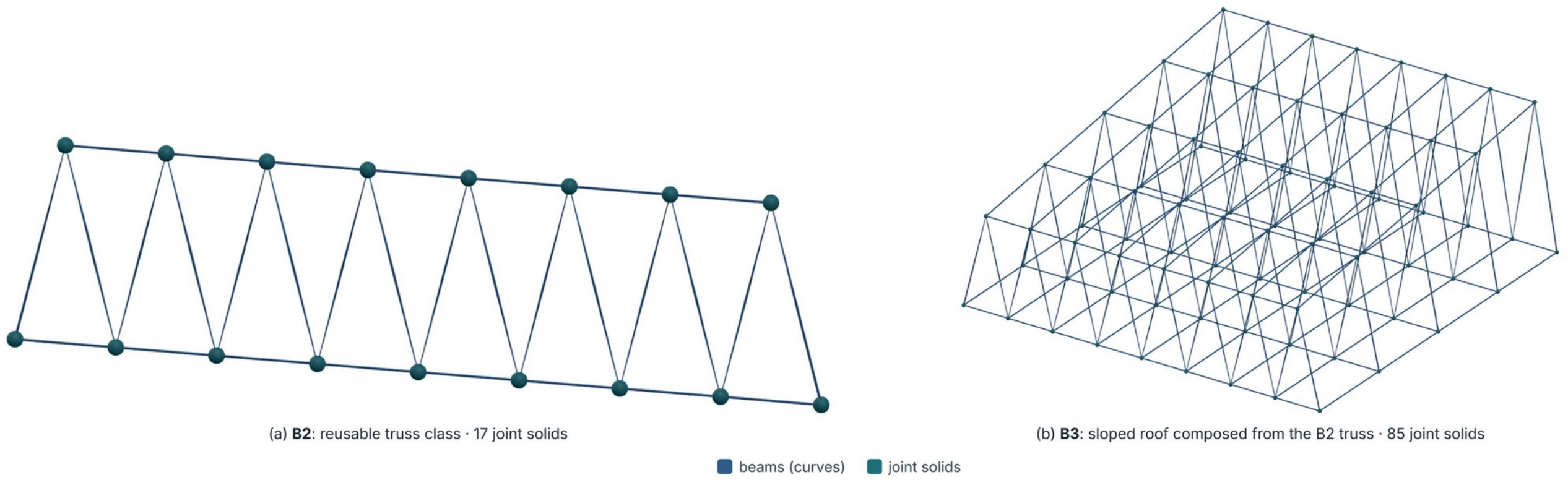

Figure 12. Case 4: (a) the truss class of benchmark B2 and (b) the sloped roof of B3, which reuses the truss class five times.

The case compares .mt with visual programming on geometry for which an independent reference exists: reuse of a declared class is set against reuse of a copied cluster (RQ1). A comparison of joint coordinates, member counts and order with exports of the reference definitions requires Rhino and is left to subsequent work.

# 6 Evaluation and results

## 6.1 Protocol

Measures for RQ1 are the size of each case and the object-oriented declarations in actual use (Table 5), and the lines, tokens and declared facts of a rib class and a rib configurator in .mt and in ParaPy, GDL, ESP and CadQuery, of which only the .mt version was executed (Table 6). They further include agreement with published data, computed independently of LOOM (Table 7), and robustness over sampled parameter spaces following Amadori et al. (2012). Robustness is the share of samples that evaluate to closed solids, with every refusal and failure classified as a declared check or a kernel failure and, where possible, traced to its source line (Table 8). For RQ2, the authorship of the case models by coding agents is reported, and the mapping of .mt constructs to the knowledge graph (Table 3) is examined in the cases. A pilot with two runs per model on four wing tasks (Table 9) compares library tools without a language model, local models with 8 and 27 billion parameters and an external model. In addition, the contribution of library classes to the knowledge graph is measured, a static impact analysis on the graph is checked against evaluation (Table 10), and the graph is used to find reusable classes for a new design. For RQ3, the outcomes of the robustness samples, of a systematic fault injection and of the geometric tests of Case 2 are classified by the stage at which verification acts. The robustness results are from uniform random sampling and the agent results from a pilot.

## 6.2 RQ1: Expressiveness, declared information and understanding

An illustrative measurement on the rib class and the rib configurator (Table 6) shows that .mt is not the most compact representation: the same task needs two to three times the tokens of ParaPy, GDL or CadQuery. The difference is largely declared information: .mt declares 42 facts in the rib class against 9 in the other languages, giving the lowest number of tokens per declared fact, and a lower share of punctuation tokens than Python and Lisp. Because only the .mt version was executed, the comparison shows a difference in declared information, not in modelling effort.

| Representation | Rib class lines / tokens | Configurator lines / tokens | Punctuation share | Declared facts | Tokens per fact |
| --- | --- | --- | --- | --- | --- |
| .mt | 27 / 199 | 39 / 266 | 35 % | 42 | 4.7 |
| ParaPy | 18 / 104 | 21 / 126 | 51 % | 9 | 11.6 |
| GDL | 8 / 90 | 11 / 126 | 59 % | 9 | 10.0 |
| ESP | 11 / 51 | 21 / 87 | 10 % | 9 | 5.7 |
| CadQuery | 5 / 59 | 6 / 86 | 51 % | 9 | 6.6 |

Table 6. Preliminary size and declared information for a rib class and a rib configurator. Rib geometry is omitted in all versions, and only the .mt version was executed.

The model of five commercial robots in Case 3, separate from the modular robot configurator sampled below, allows a comparison with published data that does not depend on LOOM. For each of the five commercial robots, the nominal reach implied by the transcribed Denavit–Hartenberg parameters, taken as $|a_2| + |a_3| + d_5$, was compared with the published reach, and the position of the tool flange computed by LOOM was compared with an independent forward-kinematics calculation in two poses: all joints at zero and the default pose of the model (Table 7). The transcribed data reproduce the published reach within 0.1 mm, and the kinematic chain constructed in .mt coincides with the independent calculation within the reported precision.

| Robot | Published reach | Reach from transcribed data | Deviation of tool flange, two poses | Evaluation |
| --- | --- | --- | --- | --- |
| UR15 | 1300 mm | 1300.0 mm | 0.0 mm | 6.0–6.8 s |
| UR20 | 1750 mm | 1750.0 mm | 0.0 mm | 6.0–6.1 s |
| UR30 | 1300 mm | 1300.0 mm | 0.0 mm | 6.0 s |
| UR18 | 950 mm | 950.0 mm | 0.0 mm | 6.1 s |
| UR8 Long | 1750 mm | 1749.9 mm | 0.0 mm | 6.0 s |

Table 7. Model of five commercial robots compared with published data. The deviation is the distance between the tool-flange position constructed in LOOM and an independent forward-kinematics calculation, at zero joint angles and in the default pose.

The robustness evaluation included parameter values beyond the nominal configurations, including values that violate the declared checks of the models (Table 8). The floor fixture was sampled over a length of 1.2–3.6 m, a width of 0.8–2.2 m, a height of 0.3–1.0 m, a tunnel height of 0.05–0.4 m and a clamp reach of 0.1–0.3 m. The open state and the locator and clamp factories were selected randomly. The rail fixture was sampled over comparable ranges for its six dimensional parameters. The modular robot was sampled with four to seven axes, three actuator and two link alternatives per joint, link lengths of 0.12–0.5 m and joint angles within ±90°.

Of the 60 configurations generated for each fixture, 44 floor fixture configurations (73%) and 56 rail fixture configurations (93%) produced valid geometry. All 16 rejected floor fixture configurations violated the limits declared at line 21 of the floor assembly, while the four rejected rail fixture configurations violated those declared at line 23 of the rail assembly. No configurations that satisfied the declared checks failed in the geometric kernel. For the modular robot, 26 of the 32 configurations (81%) produced valid geometry, while six failed in the geometric kernel. Two of these failures were traced through five nested classes to line 120 of the adaptive link class, which was accessed through the offset hollow link. The remaining four failures were detected during tessellation and could not be traced to a specific source line. Although all six failed configurations contained an offset link, this component was also present in most of the valid configurations. The underlying cause of these failures has therefore not yet been established. Figure 13 illustrates the sampled floor fixture configurations in relation to the declared limits and the sequence of nested classes associated with one of the traced kernel failures.

Amadori et al. (2012) evaluated the robustness of template-based CAD models as the proportion of configurations that regenerate successfully. Using 50 randomly sampled configurations per test, they reported robustness values between 64% and 100% for a transport aircraft, an industrial robot and a micro air vehicle. The evaluation presented here differs in that sampling was not restricted to the declared design space. This allows a distinction between configurations that are rejected because they violate declared design requirements and configurations that fail during geometric construction. Consequently, the reported percentages are not directly comparable with those of Amadori et al. (2012). Further evaluation using Latin hypercube sampling and extending the robustness study to the aircraft configurator is left for future work.

| Model | Samples | Valid closed solids | Refused by a declared check | Kernel failures | Time per evaluation |
| --- | --- | --- | --- | --- | --- |
| Floor fixture | 60 | 44 (73 %) | 16 | 0 | 0.6 s |
| Rail fixture | 60 | 56 (93 %) | 4 | 0 | 0.6 s |
| Modular robot | 32 | 26 (81 %) | 0 | 6 | 5.7–11 s |

Table 8. Robustness pilot with uniform random sampling beyond the nominal values. Valid means that all solids are closed with positive volume. Interference between units was not checked.

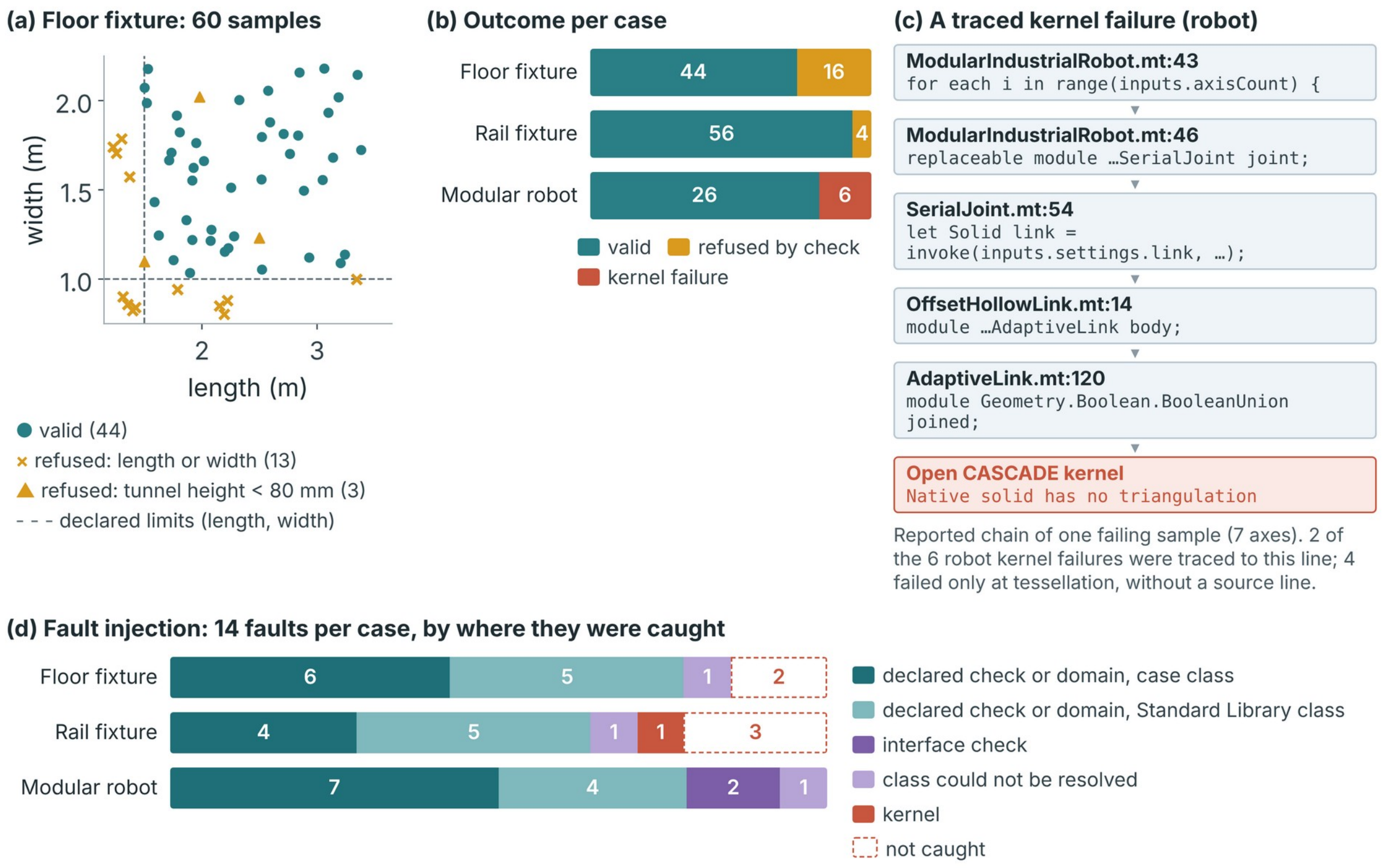

Figure 13. Robustness pilot (Table 8) and fault injection. (a) Floor-fixture samples against the limits declared in FloorAssembly.mt. (b) Outcome per case. (c) Source-line chain of a robot kernel failure. (d) The 42 injected faults of Section 6.4 by where they were caught.

New concepts were added to the cases as classes that declare an existing interface: a NACA airfoil section and a double-bubble fuselage in Case 1, a relieved locator pin in Case 2 and a further actuator in Case 3. Each became selectable in every model that uses the corresponding slot, and usable by the agent, without changes to those models. Repeated on a copy of the library, a 41-line class for a hypothetical actuator, scaled from the FHA-25C and implementing the actuator interface, required no change to any other file: after the library was re-indexed in 28 s, the tool that finds classes producing an actuator listed it among 11 producers, and the modular robot evaluated with it at the first two joints or at the third, producing 19 closed solids in each case.

## 6.3 RQ2: Agent authoring, knowledge graph and agent harness

The .mt class libraries developed for the four case projects comprise approximately 1,700 non-empty lines of code (Table 5) and were written using general-purpose coding agents, Codex and Claude, despite .mt not being available during the training of these models. The underlying Standard Library classes, including approximately 1,800 lines added to support the cases, were developed differently. The author defined the class structures and templates, while the implementation was developed iteratively with chat-based language models. The coding agents used the language documentation, examples and LOOM error messages available in the repository and worked under the guidance of the developers. These results demonstrate the feasibility of using coding agents with a previously unseen modelling language. However, the development effort was not systematically evaluated, as the number of iterations, failed evaluations and human corrections was not recorded. Unlike existing text-to-CAD approaches (Khan et al., 2024; Mallis et al., 2025; Gong et al., 2026), the agents developed reusable class libraries with declared contracts rather than generating individual CAD models or scripts.

A separate pilot study evaluated agents operating within LOOM's harness, where model modifications are performed through tools derived from the declared contracts rather than through direct editing of .mt code. The study consisted of two runs per model on four wing modelling tasks (Table 9). The 27-billion-parameter model successfully completed three of the four tasks with verified model changes, including one task that required correcting an initially rejected proposal. The 8-billion-parameter model did not produce any verified changes. The spar modification task was successfully completed only by the external model, which was evaluated exclusively on that task. Given the limited number of tasks and repetitions, the observed differences cannot be attributed to model size alone. The study did not evaluate the individual contribution of the knowledge graph or compare the harness-based approach with agents directly editing .mt code or generating CadQuery models. A more systematic comparative evaluation of these approaches remains part of future work.

| Task | Library tools (no model) | qwen3:8b | qwen3.8 (27B) | External model |
| --- | --- | --- | --- | --- |
| A Replace ribs with nine ribs | No rule for the request | Edit as text, or one refused edit | Verified at first attempt (35 s) | Not run |
| B Two more ribs after rib3 | Station beyond the tip; preview fails | One refused edit, then stops | Refused, repaired, verified (34 to 57 s) | Not run |
| C Compose a ribbed wing | Solid only | No valid edit | Verified at first attempt (32 s) | Not run |
| D Add a spar | No method | Text only | Not verified in two runs | Verified at second attempt |

Table 9. Pilot results, two runs per model (pilot data).

In Case 2, the knowledge graph retains the dependency between the contact frames published by the product classes and the fixture units placed at them, and the method parameters through which the factories are selected. In Cases 2 and 3, eligibility is declared rather than inferred: only classes that implement the locator, clamp, actuator or link interface are offered for the corresponding slot, which limits the agent's choices to substitutions that the model admits.

The graph also carries the knowledge of the library classes on which the cases are built (Table 10). Counted over the classes that each case reaches, Standard Library classes contribute 73–78% of the declared checks and nine of the ten interfaces of Case 1, and the two classes of Case 3 rest on 26 library classes. Masking the library classes to their names and output types removes from the graph the interface of the joint slot of the modular robot and every class that implements it, as well as every candidate for the airfoil slot of the aircraft configurator, since these are declared only in the library.

Whether the graph shows which parts of a model follow a change was tested on 22 single-parameter changes in the three cases. A script of about 110 lines propagated each change through the dependency and binding edges of the index, and its prediction was compared with the classes that changed when the model was evaluated. With the full graph, the affected classes were predicted with a precision of 0.87 and a recall of 0.84. With the library classes masked to their names and output types, the recall fell to 0.40 (Table 10). A change of the clamp reach, for example, also changes the fixture base, because the declared bounds of the base include the reach. Most misses were instances of modules named body, which the evaluated indexer omits because the name collides with the symbol path of the algorithm body. With these 14 instances renamed in a copy of the library, the recall rose to 0.93 at a precision of 0.82. The remaining misses are classes selected through class names held in record values, such as the links of the robot joints.

| Case | Classes (case + library) | Elements / bindings | Declared checks (case + library) | Re-index after saving one class | Affected classes, precision / recall (full graph; library masked) |
| --- | --- | --- | --- | --- | --- |
| 1 Aircraft configurator | 29 + 59 | 2,163 / 3,145 | 11 + 29 | 6.5 s | 0.90 / 0.89; 0.86 / 0.58 |
| 2 Body-in-white fixtures | 6 + 15 | 595 / 822 | 3 + 10 | 1.7 s | 0.92 / 0.87; 1.00 / 0.27 |
| 3 Modular robot | 2 + 26 | 663 / 1,127 | 4 + 14 | 1.4 s | 0.72 / 0.70; 0.85 / 0.14 |

Table 10. Knowledge graph of the cases and impact analysis. Counts cover the classes reached from the case models, inherited declarations included. Precision and recall compare the classes predicted from the graph with evaluation for 8, 8 and 6 changes, with the full graph and with the library classes masked.

The graph was also used for a design that the library does not contain, the structure of a conceptual submarine pressure hull (Figure 14). A text search for submarine or hull finds no class. Declared interfaces and slots lead to the station body and to the sectioned fuselage of Case 1, which the hull extends with a new station law. The hull with frames, stringers and bulkheads reuses 33 classes, about 900 lines of which come from the Standard Library and Case 1, and adds 85 lines. Its 27 ring frames were then built in three ways, each found along a different kind of edge in the graph. Plan A follows the classes that existing assemblies feed with a fuselage body and reuses the frame class of Case 1 with four lines. Plan B searches by port types for classes that take a solid and a planar frame, and composes each frame from a slice of the hull and its inner solid with 12 lines. Plan C follows the implementers of the rib interface to the lightened rib of Case 1 and repeats its pattern, a slice with a circular hole, with 15 lines. Plans A and B give identical frames, and Plan C agrees within 0.4 % per frame because it cuts a circle where the inner surface is a spline. Concept tags and free-text summaries alone return 68 candidates, mostly unrelated, while interfaces, compositions and port types carried each plan.

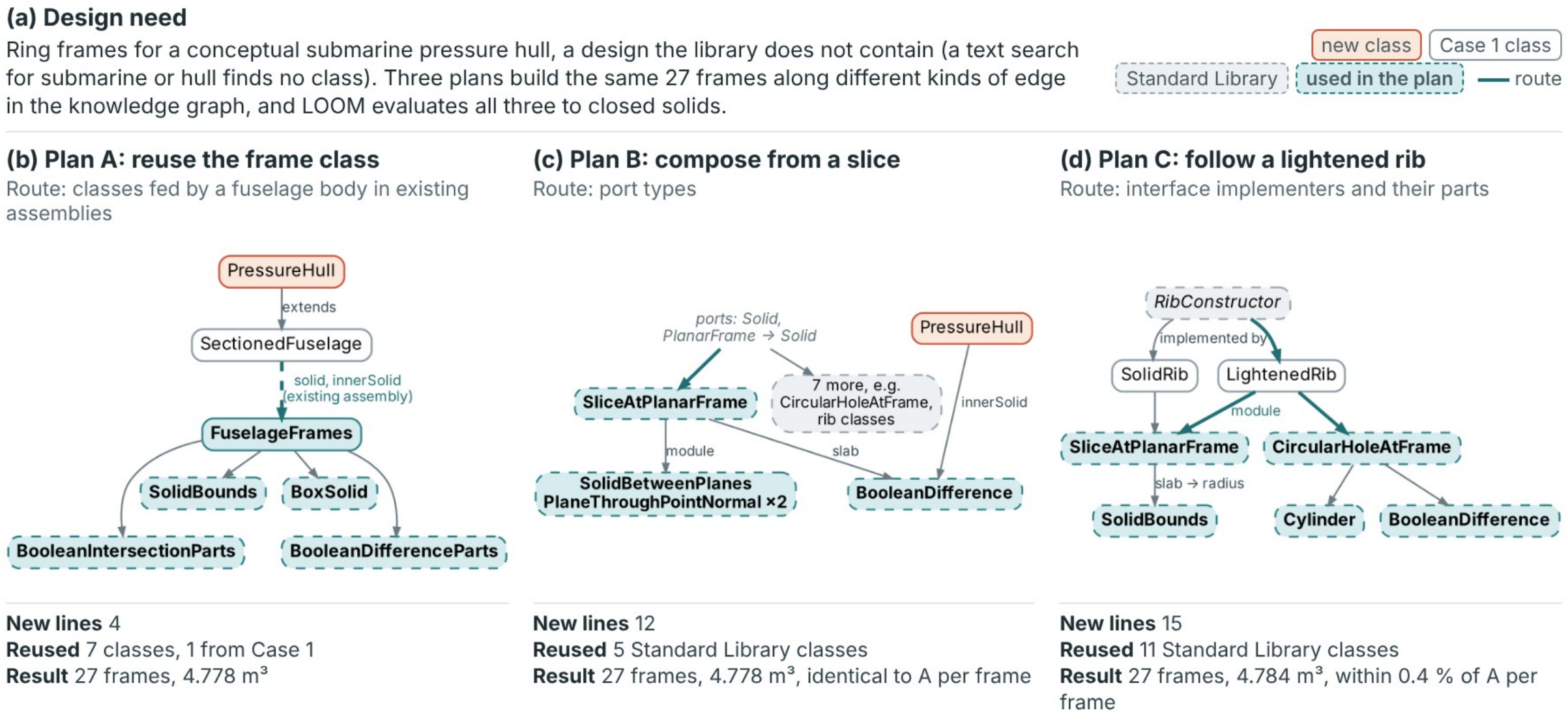

Figure 14. Three plans for the same ring frames of a submarine pressure hull, found through the knowledge graph. (a) Design need. (b–d) For each plan, the route followed (bold edges), the classes it suggests, and the new lines, reused classes and result evaluated in LOOM.

## 6.4 RQ3: Verification and effort

The cases illustrate three levels of model verification.

- First, declared checks reject invalid configurations before geometry is constructed and identify the corresponding source line, as demonstrated by all rejected fixture configurations.
- Second, exact geometric tests identify violations that cannot be expressed through the current declared checks. In Case 2, intersection volume calculations at the nominal open and closed states confirmed that neither the fixture units penetrated the product nor distinct fixture units penetrated each other, using a threshold of $10^{-9}$ $m^3$. However, potential collisions during motion between these states were not evaluated.

- Third, failures within the geometric kernel can only be identified during evaluation. Of the six kernel failures in the modular robot case, two were traced to a specific source line within nested library classes, while the remaining four could not be traced, revealing a limitation in the current implementation. Together with the hole-radius example in Section 4.4, these results support the rationale behind R4, that model validity cannot always be established without evaluation, and R7, that evaluation can be automated and diagnostic information returned to the agent. An assessment of the potential reduction in engineering time remains a subject for future work.

A systematic fault injection complemented the sampling. In the floor and rail fixtures and the modular robot, one input at a time was set to zero, to a negative value or outside a declared range, or a class of the wrong role or an unknown class was selected. Of these 42 faults, 31 were refused by a declared check or domain, 14 of them in Standard Library classes reached through up to five nested classes. Two were refused by the interface check of the robot's actuator and link selections, three because the class could not be resolved and one by the kernel. In total, 32 were traced to a source line or a named parameter. Five faults were not caught. A negative rail height produced closed solids although the value has no physical meaning. Clamp or support factories assigned directly as locator or clamp factories were accepted, because factories are typed by their method signature, and the interface-based eligibility of Section 5.2 applies only to the factories offered. Of a further 52 extreme but not necessarily invalid values, from a quarter to four times the nominal value, 20 were refused and 32 accepted.

## 6.5 Views and performance

The evaluation times of the nominal models, including tessellation for 3D visualisation, were 0.3 s for the truss, 0.6–3.7 s for the fixtures, 6–9 s for the robots and 16–34 s for the aircraft (Table 5). The relatively long evaluation times of the aircraft models limit the number of configurations that can be assessed in robustness studies and the number of verification and correction iterations that an agent can perform within a reasonable time. Reducing these evaluation times is therefore a priority for further development.

# 7 Discussion

## 7.1 What is and is not new

.mt builds on established concepts such as object orientation, typed contracts, class libraries and synchronised views, which are already present in Modelica and KBE languages. In particular, .mt draws on the modelling principles of Modelica and applies them to engineering models that are constructed rather than simulated, as demonstrated in this paper for exact geometric modelling. The novelty lies in combining an open modelling language and an extensible vocabulary with explicit typed connections, a model structure that can be analysed without execution, reuse without manual curation, and an agentic harness that operates directly on the declared model contracts. A fundamental difference from conventional KBE languages and agents operating through CAD interfaces is that the declarations used to construct and configure a model also define the scope of permissible agent-generated modifications and the conditions under which they are accepted. However, KBE languages and High Level Primitives provide more mature capabilities for deriving discipline-specific models, ESP offers analytical sensitivities and integration with engineering analysis, and CPACS benefits from established standardisation and a wider user community. Developing a geometry library within Modelica represents a possible alternative to .mt, although its acausal connection semantics and unrestricted use of external functions conflict with requirements R4 and R7.

Whether .mt can be classified as a KBE language depends on the definition of KBE, for which there is still no consensus (Kügler et al., 2023). According to technology-oriented definitions that characterise KBE as the integration of object-oriented programming and geometric modelling, .mt can be regarded as a continuation of the approaches introduced by ICAD, GDL, ParaPy and High Level Primitives. However, definitions that emphasise the automation of repetitive engineering tasks or the transfer of organisational knowledge suggest a distinction. Rather than focusing on how individual engineering tasks are automated, .mt addresses how engineering models are represented to support automation more generally. The contribution of this paper is therefore independent of whether .mt is classified as a KBE language. The challenges documented in the KBE literature are considered relevant to digital product development more broadly, particularly because all engineering software, including KBE systems, depends on how models and their associated knowledge are represented. In this respect, .mt follows the direction proposed by Verhagen et al. (2012) towards machine-readable, domain-specific knowledge models with traceability to their software implementation. However, rather than maintaining traceability between a separate knowledge model and its implementation, .mt integrates both within the same model description.

## 7.2 What the cases show

The cases demonstrate that product configuration and model regeneration can be achieved without writing case-specific automation procedures. The three aircraft, three fixtures and five commercial robots are configured from shared classes, and changes to quantities, dimensions or components regenerate the models without additional scripts. New concepts, such as the NACA section, the relieved locator and an additional actuator, were introduced through classes implementing existing interfaces. These classes became available to all models using the corresponding interfaces and were automatically included in the knowledge graph and made accessible to the agent. In a conventional template-based framework, introducing such concepts would typically require the development and maintenance of corresponding templates, instantiation procedures and user interfaces (Table 4). The cases required generic extensions to LOOM, including section lofts, sweeps and additional record types that are currently defined within the implementation (Section 7.3). However, these extensions increased the general modelling capabilities of LOOM rather than automating individual engineering tasks. The development of the case libraries using coding agents also demonstrates that agents can contribute to both the creation and utilisation of engineering knowledge. This knowledge is represented in a format that engineers can read and modify and that LOOM can verify. This has implications for the knowledge acquisition bottleneck identified by Kügler et al. (2023), although the acquisition of engineering knowledge from documents, domain experts and product data remains outside the scope of this work (Section 7.3).

The cases build upon several established approaches in design automation. The aircraft configurator follows similar principles to the High Level Primitives introduced by La Rocca and van Tooren (2008), where aircraft configurations are composed of reusable modelling entities. The difference lies in the use of declared contracts and an open modelling language. Similarly, the modular robot configurator follows the high-level CAD template approach of Tarkian et al. (2012), in which the geometry of robot links adapts to the selected actuators. The implementation of five commercial robots provides two additional means of verification. First, the reach calculated from the published robot parameters is compared with the manufacturer's specifications (Universal Robots, n.d.). Second, the flange position generated in LOOM is compared with an independent forward kinematics calculation using the same parameters. In the fixture case, the naming conventions and programmatically defined holder library used in the CAD toolbox presented by Johansson (2019) are replaced by typed contact frames and reusable unit classes implementing declared interfaces. The resulting models also provide an explicitly defined configuration space that could be explored using optimisation methods similar to the evolutionary algorithm presented by Arnaoutis et al. (2023). However, fixture layout synthesis and physical analysis are not addressed in this work. Finally, the sloped roof case demonstrates an alternative to visual programming, with the primary contribution being the representation of reusable design knowledge through classes and typed contracts rather than the introduction of new geometric modelling capabilities.

### 7.3 Limitations

The evaluation has several limitations. The number of cases is limited, the geometries are conceptual, and the tasks, models and baselines were developed by the author. The ParaPy, GDL and ESP implementations used in the preliminary comparison were not executed, and the Grasshopper references for Case 4 have not yet been collected. The robustness evaluation was based on a pilot study using random sampling, the fault injection varied one input at a time, and the agent evaluation was limited to two runs per model. Modelling effort and model comprehension were not evaluated. The contribution of the knowledge graph was assessed by static analysis and a reuse example rather than by agents working with and without it. Such a controlled comparison, also with template-based KBE, is the subject of ongoing work. As a newly developed language, .mt has not been part of the training data of existing language models. The ability of coding agents to develop the case libraries using the repository as context demonstrates the feasibility of modelling with frontier models. However, the extent to which smaller models can perform similar tasks and the amount of human guidance required remain to be investigated. The structured tools provided by the harness are intended to facilitate the use of smaller models. The quality of the case models reflects the combined contributions of the coding agents and the developers who guided them. Agent performance is also dependent on model capability, context length and prompting. The current .mt syntax requires inputs to be declared in both the signature and the configuration, and shared parameters must be explicitly bound for each instance. Combining these declarations and introducing pass-through bindings could reduce repetition while maintaining explicit parameter definitions. Contracts currently lack support for tolerances and geometric constraints, and LOOM operates as a local, single-user environment.

.mt addresses the challenges identified in Table 1 that relate directly to the representation of engineering models. It does not enforce a development methodology, support knowledge acquisition from documents, domain experts or product data, or provide a systematic approach to identifying suitable tasks for automation. These remain broader challenges within design automation (Verhagen et al., 2012; Kügler et al., 2023). Furthermore, the adoption of a new modelling language may be challenging given the tendency of organisations to favour established commercial tools over in-house software development (Verhagen et al., 2012).

Although the underlying language constructs, including classes, contracts, interfaces, inheritance, replaceable components and verified changes, are not specific to geometry, the current implementation is primarily developed for geometric modelling. Its native operations are geometric, and unit support is limited to length and angle. Applicability to other engineering domains has therefore not yet been demonstrated. Record types are currently defined within the implementation rather than in .mt (Section 3.6), requiring additional record types to be implemented for the robot and fixture cases. Parameter domains define admissible values for individual parameters but cannot represent geometric feasibility involving multiple parameters (Section 4.4). In Cases 2 and 3, the fixture parameters and robot joint records do not have declared domains, making the declared checks the only means of verifying their validity. Factories are checked by their method signature only, so their interface eligibility is not enforced when they are assigned directly (Section 6.4). Class names held in record values are not linked to their classes in the knowledge graph, and the evaluated indexer omits modules named body (Section 6.3). Some domain violations that could be identified through static analysis are currently detected only during evaluation, and errors occurring during tessellation cannot yet be traced to the corresponding source line. Thirteen of the 56 declared operations have not yet been implemented, evaluation of the aircraft configurator takes between 16 and 34 s, and STEP export is not supported by this version of LOOM.

### 7.4 Outlook

This paper introduced .mt and demonstrated its application to exact geometric modelling. However, the main potential of .mt lies in its ability to support multidisciplinary engineering, which will be investigated in subsequent papers. Contracts could be extended to describe materials, mass properties, kinematic joints and physical responses relevant to different engineering disciplines, while configuration domains could define design variables for optimisation. The same composition principles used to model wings, fixtures and robots could be applied to products and larger systems. Agentic harnesses could consequently extend beyond geometric modelling to engineering analysis, optimisation, production planning and life-cycle assessment. An open modelling language would allow agents to operate directly on engineering models and their declared knowledge, reducing the need for application-specific adapters. From a practical perspective, the approach does not eliminate modelling effort but changes how and when it is invested. Contracts, domains and checks require an initial modelling effort, but once established, they can support configuration, model reuse, design review and agent-based automation. The extent to which these benefits compensate for the initial modelling effort remains to be investigated.

# 8 Conclusions

Closed and proprietary model descriptions have hindered integration in product development. Automation approaches built on top of these models, ranging from template-based procedures to agents interacting with CAD interfaces, introduce additional layers of adapters and procedures without addressing the underlying problem.

This paper introduces .mt, an open modelling language that applies object-oriented design principles to engineering models. Initially demonstrated within the geometric domain, .mt is designed to provide model descriptions that are interpretable by both engineers and machines. LOOM, the implementation of .mt, provides synchronised model views, an automatically derived knowledge graph, model reuse without manual curation, and an agent harness whose tools read the model's own contracts and check edits against them.

The central principle is that design knowledge is declared rather than encoded into task-specific procedures. Each declared class extends both the reusable engineering knowledge of an organisation and the range of tasks that can be automated. Rather than requiring a predefined procedure for each task, an agent dynamically plans a path through the knowledge graph in response to a request, while LOOM verifies the validity of its proposals.

Four case studies across aerospace, automotive production, robotics and architecture demonstrate the applicability of this approach. The results include configurators of realistic size constructed from shared classes, a reproduction of the published reach of five commercial robots, valid geometry in 44 of 60 and 56 of 60 sampled fixture configurations without kernel failures, and in 26 of 32 sampled configurations of a modular robot. Every refusal in the robustness studies was traced to a declared check. Furthermore, the verification mechanism distinguishes between constraint-based refusals, geometric test failures and geometric kernel failures.

In answer to RQ1, .mt expressed configurators of realistic size in four domains through shared classes, declared more information per class than the compared representations at a higher token count, and reproduced the published reach of five commercial robots. In answer to RQ2, general-purpose coding agents wrote the case models of all four cases, and the declared structure yields dependencies, eligibility and contracts without execution. Library classes contribute about three quarters of the declared checks, and the graph predicted the classes affected by a change with a recall of 0.84, against 0.40 without the library classes. A pressure hull that the library did not contain was assembled from 33 classes found through the graph and 85 new lines, and the graph offered three different plans for its frames. In a small pilot, a 27-billion-parameter local model planned, repaired and completed verified changes for three of four tasks through tools derived from these contracts. In answer to RQ3, verification separated refusals by declared checks, failures of geometric tests and kernel failures, traced every refusal and part of the kernel failures to source lines, and exposed where traceability is still missing. Of 42 injected faults, 36 were refused by declared checks, domains, interfaces or class resolution and one by the kernel, while five, among them factories of the wrong role, were not caught. Together, these results support the conditions on which the hypothesis of Section 1.4 depends. Whether agents automate design tasks more effectively and with less effort on .mt than through CAD interfaces remains to be tested in controlled comparisons.

While this paper establishes the geometric foundation of .mt, subsequent papers investigate its extension towards multidisciplinary engineering, where the same declared models incorporate analysis, production and life-cycle information.

# 9 Data and code availability

The version of LOOM evaluated in this paper, 0.3.0-experiment.4, together with the models and data of the cases, is available on the branch paper_Modelling_Templates of the repository https://github.com/LiUAutomationLab/LOOM (https://github.com/LiUAutomationLab/LOOM/tree/paper_Modelling_Templates). The evaluated release is revision 9bcf22e, followed on the branch by snapshot 17892fb with minor fixes and one further example. The main branch (https://github.com/LiUAutomationLab/LOOM/tree/main) contains the latest version of LOOM, with further capabilities that will be reported in subsequent papers. The scripts and data of the knowledge-graph analyses in Section 5.3, including the pressure hull example, are available from the author on request.

# 10 Declarations

Use of generative AI: the .mt models of the case studies were written with the coding agents OpenAI Codex and Anthropic Claude under the direction of the author, and the lower-level Standard Library classes were populated by the author in iteration with chat-based language models from a class structure and templates that the author defined, as described in Section 6.3. Generative AI tools were also used to assist in drafting and revising the manuscript and in checking references. The author reviewed all content and takes full responsibility for it. Author contributions (CRediT): Mehdi Tarkian: Conceptualization, Methodology, Software, Validation, Formal analysis, Investigation, Resources, Data curation, Writing – original draft, Writing – review & editing, Visualization, Project administration. Funding: this research did not receive any specific grant from funding agencies in the public, commercial, or not-for-profit sectors. Conflict of interest: none declared. The author has no known competing financial interests or personal relationships that could have appeared to influence the work reported in this paper.